\documentclass[pdflatex,sn-nature, twocolumn]{sn-jnl}

\usepackage{graphicx}%
\usepackage{multirow}%
\usepackage{amsmath,amssymb,amsfonts}%
\usepackage{amsthm}%
\usepackage{mathrsfs}%
\usepackage[title]{appendix}%
\usepackage{xcolor}%
\usepackage{textcomp}%
\usepackage{manyfoot}%
\usepackage{booktabs}%
\usepackage{algorithm}%
\usepackage{algorithmicx}%
\usepackage{algpseudocode}%
\usepackage{listings}%
\usepackage{lineno}

\theoremstyle{thmstyleone}%

\theoremstyle{thmstyletwo}%

\theoremstyle{thmstylethree}%
\begin{document}

\title[Article Title]{Exceptional points reshape nonlinear dynamics in multimode semiconductor lasers}

\author[1]{\fnm{Artem} \sur{Prokoshin}}
\equalcont{These authors contributed equally to this work.}

\author[1]{\fnm{Xiangpeng} \sur{Ou}}
\equalcont{These authors contributed equally to this work.}

\author[1]{\fnm{Saud} \sur{Alabdulal}}

\author[1]{\fnm{Aram} \sur{Mkrtchyan}}

\author*[1]{\fnm{Yating} \sur{Wan}}\email{yating.wan@kaust.edu.sa}

\affil[1]{\orgdiv{Integrated Photonics Lab}, \orgname{King Abdullah University of Science and Technology (KAUST)}, \orgaddress{\city{Thuwal}, \postcode{23955}, \country{Saudi Arabia}}}

\abstract{Exceptional points (EPs) \cite{miri2019exceptional} are well established for tailoring the linear properties of lasers \cite{liertzer2012pump}, yet their effect on the nonlinear, multimode states above threshold remains largely unexplored \cite{gao2024dynamic}. We study this regime in two evanescently coupled quantum-dot Fabry-Pérot lasers in a gain-loss configuration \cite{hodaei2014parity}. Near the EP, lasing is suppressed and revived \cite{peng2014loss, brandstetter2014reversing} at nonlinear critical points, distinct from the spectral EP, and the output power scales as the square root of the current offset. Non-Hermitian spectral selection and nonlinear gain competition then result in single-mode lasing about 10 nm from the gain peak, which linear threshold analysis does not predict. Carrier-mediated coupling between the cavities also destabilizes continuous-wave lasing near the critical point and produces neuron-like intensity spiking at rates electrically tunable from 100 Hz to 0.5 MHz. At the critical point, the output power becomes highly sensitive to the phase of back-reflected light, with a responsivity that diverges faster than the output-power noise because the Petermann factor remains finite, improving single-shot phase measurement resolution \cite{wang2020petermann, wang2026exceptional}. These results show how an EP can reshape collective laser dynamics and enable optical phase sensing away from the degeneracy itself.}

\maketitle

Exceptional points (EPs) are non-Hermitian degeneracies at which both eigenvalues and eigenvectors coalesce, giving rise to nonanalytic spectral responses to perturbations \cite{ozdemir2019parity, li2023exceptional}. In photonics, EPs can be accessed by tuning optical gain, loss and coupling \cite{feng2017non, el2018non, el2019dawn, wang2023non}. They have been used to enhance sensing responsivity \cite{chen2017exceptional, hodaei2017enhanced, wiersig2020review} and to control lasing thresholds and emission properties \cite{liertzer2012pump, brandstetter2014reversing, peng2014loss, ji2023tracking,  madiot2024harnessing}. Although the linear spectral properties of EPs are relatively well understood, how these degeneracies influence the nonlinear states of active systems remains an open question. Above the lasing threshold, gain saturation, carrier dynamics, and competition among optical modes determine the emitted power, spectrum and temporal stability. The linear eigenvalue spectrum alone cannot generally predict these properties.

Two questions follow. First, it is unclear which lasing state an EP selects when many longitudinal modes compete for the same gain. Pump-induced suppression and revival of lasing \cite{liertzer2012pump, peng2014loss, brandstetter2014reversing}, together with single-mode emission \cite{feng2014single, hodaei2014parity, hodaei2016single}, have established EPs as a powerful tool for controlling lasing operation. These effects are largely explained by the EP-induced changes in linear modal thresholds, which select preferred lasing states. Nonlinear theories, by contrast, predict that the interaction between EPs and gain saturation can destabilize stationary laser emission and generate multimode oscillation and frequency combs \cite{gao2024dynamic, gao2025bi}. It remains unclear how non-Hermitian spectral selection interacts with multimode gain competition in an electrically driven semiconductor laser and which lasing states and dynamical regimes this interplay supports.

Second, it is unclear whether the enhanced responsivity near an EP can be exploited without its noise penalty. At the EP, eigenmode nonorthogonality enhances the noise through the Petermann factor and can offset the gain in responsivity. Noise constraints have also been identified for nonlinear EP sensing \cite{zheng2025noise}, and enhanced sensitivity has recently been reported near the bistable transition point of a hybrid quantum system \cite{wang2026exceptional}. This raises the question of whether a nonlinear lasing transition can retain the enhanced response while avoiding the excess noise at the spectral EP. 

Semiconductor lasers provide a natural platform for investigating these questions. Their broad gain bandwidth supports many longitudinal modes that interact through gain saturation, spatial hole burning, and the shared carrier population. When two such cavities are coupled, their non-Hermitian eigenmode structure can be modified by electrical control of gain and detuning, while the spatial overlap of their optical fields enables additional carrier-mediated nonlinear interactions. The resulting system combines multimode non-Hermitian physics with nonlinear state selection and finite carrier relaxation times. The EP can therefore influence the thresholds of individual modes as well as their nonlinear competition and dynamical stability.

Here, we address these questions experimentally using two evanescently coupled semiconductor quantum-dot (QD) Fabry-P\'erot (FP) lasers \cite{norman2018perspective, zhou2023prospects} with independently driven cavities. We observe a reentrant lasing transition, in which increasing the injection current suppresses and then restores emission. At the boundaries of the non-lasing region, the emitted power follows a square-root dependence on the current offset, distinct from both the linear power onset in conventional lasers and the square-root eigenvalue splitting at a linear EP. We refer to these transitions as nonlinear lasing critical points. When lasing resumes, a single longitudinal mode dominates approximately 10 nm from the material gain maximum with a side-mode suppression ratio of approximately 25 dB, a state that linear modal-threshold analysis does not predict.

Carrier-mediated coupling between the cavities also destabilizes the laser near the reentrant lasing transition, producing a regime of neuron-like intensity spiking. The repetition rate is electrically tunable from approximately 100~Hz to 0.5~MHz, corresponding to inter-spike intervals far longer than both the intrinsic carrier relaxation time and the cavity round-trip time. The nonlinear lasing transition also enables optical phase sensing from the emitted power at the same critical point. Using coherent optical feedback, we observe a square-root dependence of the emitted power on the phase offset from the critical point. As this offset approaches zero, the differential responsivity grows faster than the measured output-power noise, with scaling exponents consistent with $-$1/2 and $-$1/4, respectively. This difference in critical scaling improves the single-shot signal-to-noise ratio, although critical slowing down limits the benefit of time averaging. Together, these results demonstrate how exceptional points can reorganize the nonlinear collective states of a multimode laser, establishing an electrically driven semiconductor platform for exploring non-Hermitian lasing criticality, emergent temporal dynamics, and optical phase sensing.

\begin{figure*}[htbp]
\centering
\includegraphics[width=0.99\textwidth]{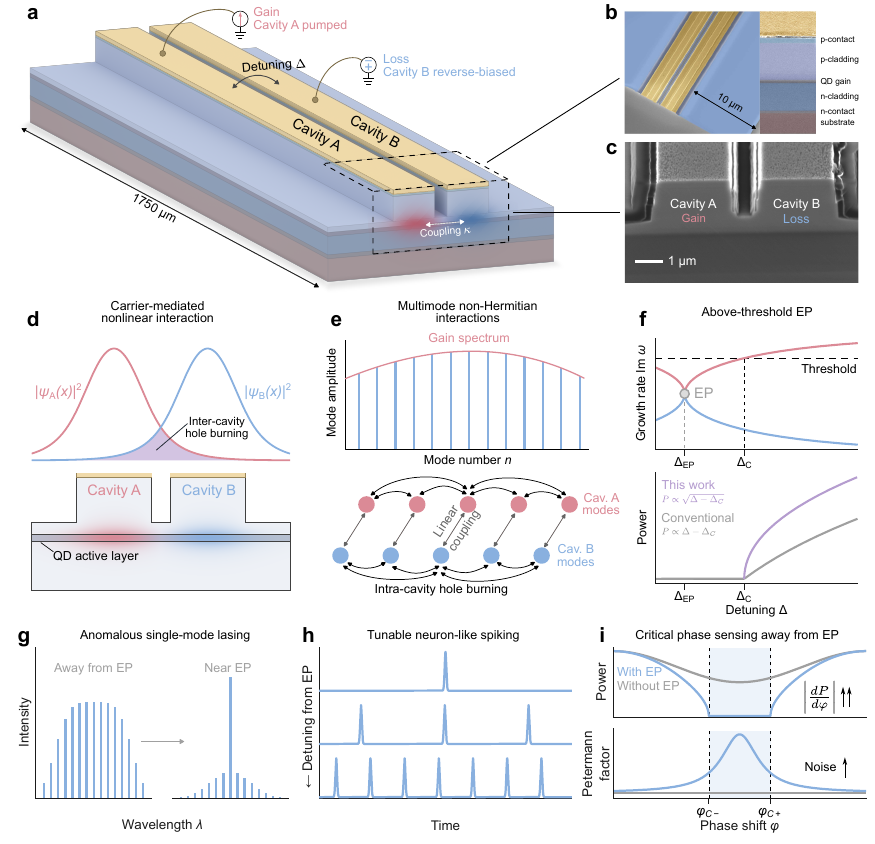}
\caption{\textbf{Nonlinear dynamics of multimode lasers near an exceptional point in evanescently coupled semiconductor quantum-dot lasers.}
        \textbf{a}, Schematic of the coupled-cavity QD FP laser used in this work. Two cavities, A and B, are coupled evanescently with strength $\kappa$ and operated in a gain–loss configuration, with the resonance detuning $\Delta$ adjustable electrically. \textbf{b}, Top-view SEM and semiconductor layer structure of the device. \textbf{c}, Cross-sectional SEM image of a coupled-cavity laser, showing the two identical cavities separated by a coupling gap. \textbf{d}, Inter-cavity hole burning due to the overlap of the intensity profiles of the modes in cavities A and B. \textbf{e}, Many longitudinal modes within the broad optical gain spectrum interact nonlinearly through gain saturation and spatial hole burning, in addition to linear coupling between the two cavities. \textbf{f}, Calculated growth-rate spectrum near the EP ($ \Delta_{\mathrm{EP}}$), and the corresponding nonlinear lasing response. The finite-power lasing branch emerges at the critical point ($\Delta_C$), exhibiting a square-root dependence on the detuning offset, in contrast to the linear power onset of a conventional laser and previous demonstrations of EP lasers. \textbf{g-i}, Schematic illustrations of the main emerging nonlinear phenomena investigated in this work. \textbf{g}, Spectral collapse to anomalous single-mode lasing near the EP. \textbf{h}, Emergence of neuron-like optical spiking near the EP, with the spiking repetition rate tunable by changing the detuning from the EP. \textbf{i}, Nonlinear critical phase sensing at a near-EP critical point. The near-EP system (blue) exhibits sharp power transitions at the nonlinear critical phases $\varphi_{C\pm}$, providing enhanced responsivity compared with the smooth response of a non-EP system (grey). Although the Petermann factor reaches its maximum at the spectral EP, it remains finite and comparatively small at the critical points, enabling enhanced phase responsivity without operating at the exact spectral EP.} \label{fig1}
\end{figure*}

\section*{Realizing a multimode non-Hermitian system}

To investigate nonlinear multimode dynamics near an EP, we use two evanescently coupled semiconductor QD FP lasers, shown in Fig. \ref{fig1}a-c. The device consists of two parallel ridge waveguides, each 2.5~$\mu$m wide and 1750~$\mu$m long, separated by a 500~nm gap. Fig. \ref{fig1}a illustrates the coupled-cavity configuration: each cavity has an independent electrical contact, allowing its gain and loss to be controlled separately. In the experiments, cavity A is electrically pumped to provide optical gain, whereas cavity B is weakly reverse-biased to introduce loss. Evanescent coupling between the two waveguides hybridizes their optical modes into coupled supermodes, whose properties depend on the relative gain, loss, and detuning of the cavities. The cross-sectional and top-view scanning electron micrographs, together with the semiconductor layer structure, are shown in Fig. \ref{fig1}b,c.

Unlike conventional two-mode descriptions of EPs, each cavity supports many competing longitudinal modes. The longitudinal mode spacing is approximately 24~GHz, while the QD gain spectrum extends over several THz, allowing tens of longitudinal modes to participate in lasing. These modes interact through gain saturation and spatial hole burning, giving rise to nonlinear competition within each cavity (Fig. \ref{fig1}e). Furthermore, the transverse intensity profiles of the two cavities partially overlap, providing a channel for carrier-mediated nonlinear interactions between the cavities through inter-cavity spatial hole burning, as illustrated in Fig. \ref{fig1}d.

To describe the coupled multimode dynamics, we introduce the slowly varying complex amplitudes $A_n$ and $B_n$ of longitudinal mode $n$ in cavities A and B, respectively. A reduced coupled-mode model takes the form:

\[
\begin{aligned}
\frac{dA_n}{dt} &= (g_A^n + i\Delta) A_n+i\kappa B_n
-\sum_{i,j,k}K^A_{nijk}A_iA_j^*A_k,\\
\frac{dB_n}{dt} &= g_B^n B_n+i\kappa A_n
-\sum_{i,j,k}K^B_{nijk}B_iB_j^*B_k.
\end{aligned}
\]

Here, $g_{A/B}^n=D_{A/B}\chi_n-\ell$ describe the complex linear mode-dependent net gain of each cavity, where $D_{A/B}$ are the bias-dependent gain coefficients, $\chi_n$ is the spectral gain profile, and $\ell$ represents optical loss. The coefficient $\kappa$ describes linear evanescent coupling between corresponding longitudinal modes of the two cavities, and $\Delta$ represents the frequency detuning between the cavities. The nonlinear coefficients $K^{A/B}_{nijk}$ account for gain saturation and spatial hole burning, coupling different longitudinal modes within each cavity. For equally spaced longitudinal modes, the relevant nonlinear interactions satisfy the frequency-matching condition $k=n-i+j$ (Supplementary Information). Thus, while the linear coupling connects modes with the same longitudinal index, the nonlinear terms introduce interactions among many modes across the gain spectrum. To account for inter-cavity hole burning (Fig. \ref{fig1}d), we extend the model to include a carrier grating induced by the spatial overlap of the cavity modal fields (Supplementary Section~\ref{sec:spatiotemporal}).

For each longitudinal mode, the linear part of these equations defines a non-Hermitian two-mode system. Its eigenvalues can coalesce when the gain-loss contrast and detuning satisfy the EP condition, $(g_A^n-g_B^n + i\Delta)^2=4\kappa^2$. Experimentally, we approach this regime by holding the bias of cavity B fixed while varying the injection current in cavity A. Increasing the current changes both the optical gain and the cavity detuning, through carrier-induced refractive-index changes (described by the linewidth enhancement factor \cite{henry1982theory}) and thermo-optic effects. The resulting trajectory through the coupled gain-detuning parameter space allows the device to access the vicinity of the EP.

The spectral EP and the nonlinear lasing transition are not necessarily located at the same parameter value. As illustrated schematically in Fig. \ref{fig1}f, the coalescence of the linear eigenmodes occurs at $\Delta_{\mathrm{EP}}$, whereas the finite-power lasing state can emerge at a distinct critical point $\Delta_C$. While the linear spectrum determines the growth rates of small optical perturbations around the non-lasing state, the above-threshold emission is governed by the nonlinear interactions between the coupled modes. This distinction provides the basis for the three phenomena investigated below: anomalous single-mode lasing (Fig. \ref{fig1}g), electrically tunable intensity spiking (Fig. \ref{fig1}h), and nonlinear critical phase sensing (Fig. \ref{fig1}i).

\begin{figure*}[htbp]
\centering
\includegraphics[width=0.99\textwidth]{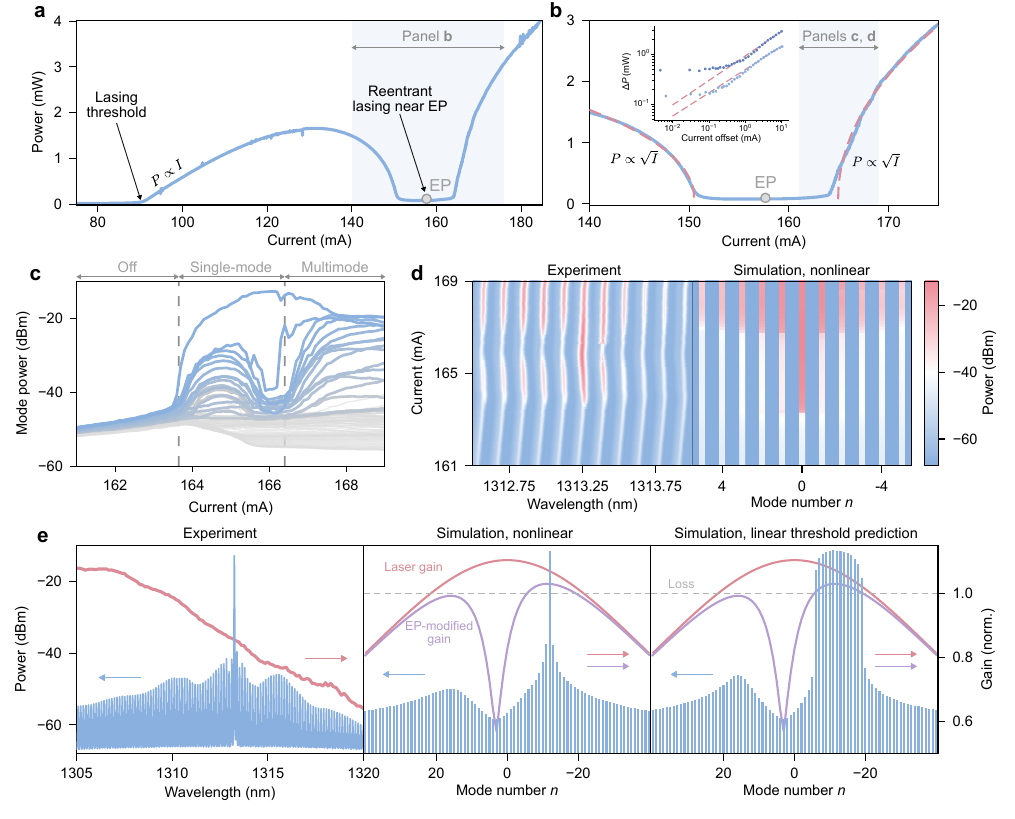}
\caption{\textbf{Reentrant critical lasing and anomalous single-mode operation near the EP.}
		\textbf{a}, Measured light–current characteristic showing the conventional linear lasing threshold, followed by suppression and subsequent revival of lasing as the system is tuned through the near-EP region. \textbf{b}, Zoom-in of the light-current characteristic near the EP. The output power exhibits a square-root dependence on the current offset near both critical boundaries, as illustrated by the fits and the log–log inset. \textbf{c}, Measured power of individual longitudinal modes as a function of injection current near the EP, revealing successive non-lasing, single-mode, and multimode regimes. \textbf{d}, Experimentally measured (left) and calculated (right) spectral evolution of the laser when increasing the pump away from the EP, showing the emergence of a single-mode lasing region near the EP. \textbf{e}, Experimental lasing spectrum (left), nonlinear multimode simulation (middle), and prediction from linear modal thresholds (right). The EP-modified gain profile results in lasing away from the material gain maximum (red curve), while the linear threshold calculation does not reproduce the single-mode lasing observed in experiment and nonlinear simulation, demonstrating the importance of nonlinear mode competition. }\label{fig2}
\end{figure*}

\begin{figure*}[htbp]
\centering
\includegraphics[width=0.99\textwidth]{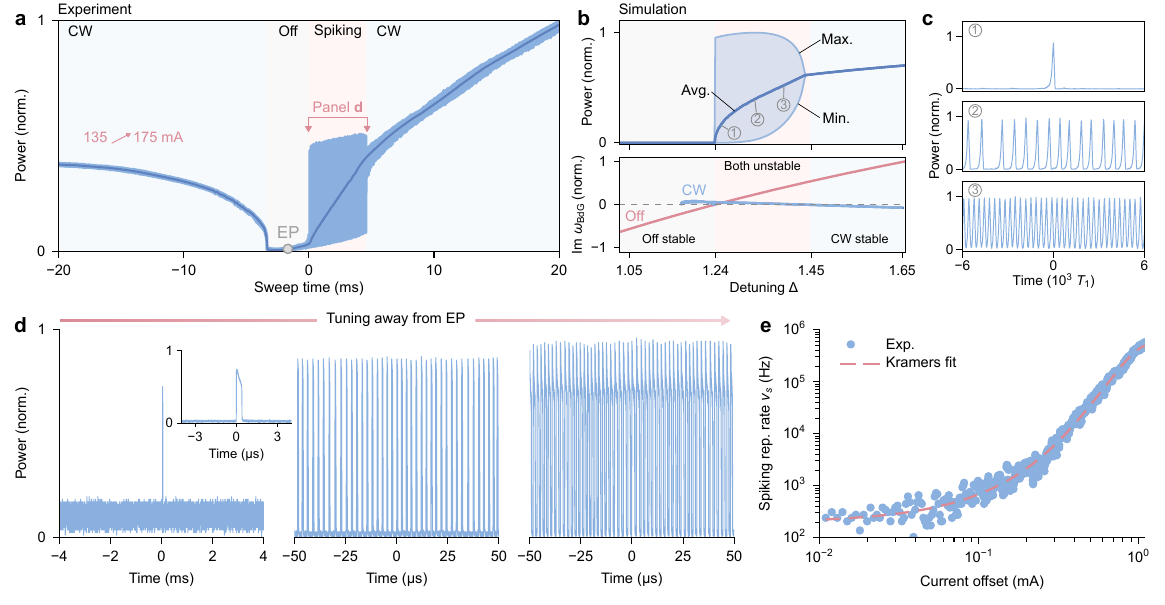}
\caption{\textbf{Neuron-like spiking near the EP.}
        \textbf{a}, Experimentally measured laser output power during an injection current sweep from 135 to 175 mA, showing the progression from continuous-wave lasing, to the near-EP non-lasing region, into spiking and subsequent continuous-wave operation. Power traces obtained in the spiking region are shown in panel \textbf{d}. \textbf{b}, Top: calculated one-dimensional bifurcation diagram, showing the dependence of output power on the cavity detuning $\Delta$. The light-blue region shows the variation of the output power, indicating a spiking region after the EP, and the dark-blue curve shows the time-averaged power. Bottom: calculated imaginary part of the Bogoliubov-de Gennes eigenvalue, which indicates an instability when becoming positive. The spiking region is predicted as the region where both the Off and the CW solutions are unstable. \textbf{c}, Simulated temporal power traces at three points indicated in $\textbf{b}$, illustrating the increase in spiking frequency as the system is tuned away from the EP. \textbf{d}, Experimental time traces at different operating points within the spiking region, showing the progression from isolated to rapidly repeating spikes. The repetition rate increases, while the characteristic pulse amplitude and shape (shown in the inset) remain approximately unchanged. \textbf{e}, Evolution of the spiking repetition rate $\nu_s$ as a function of current offset from the critical point. The red curve is a Kramers-type fit. }\label{fig3}
\end{figure*}

\section*{Nonlinear critical lasing and anomalous mode selection}

Having established the non-Hermitian multimode nature of the coupled-laser system, we now explore how the EP modifies the lasing states above threshold. Fig. \ref{fig2}a shows the measured light-current (L-I) characteristic of the device as the injection current in cavity A is increased while that of cavity B is kept constant. The curve starts with a conventional lasing threshold, where the power increases linearly with the current. Further increasing the injection current results in the suppression of lasing, turning the laser off before the lasing reappears at higher currents. This reentrant behavior is characteristic of coupled lasers operating in the vicinity of an EP \cite{liertzer2012pump, peng2014loss, brandstetter2014reversing}. As described above, the current sweep drives the system through the near-EP non-lasing region, where the growth rates of both eigenmodes become negative (Fig. \ref{fig1}f, Supplementary Fig.~\ref{fig:delta-g}).

The transitions to lasing before and after the EP exhibit the same critical scaling. Ordinary lasers \cite{coldren2012diode} and previous EP lasers \cite{liertzer2012pump, peng2014loss, brandstetter2014reversing, benzaouia2022nonlinear, ji2023tracking, gao2024dynamic} exhibit a linear power onset. Here,  the measured output power follows a square-root scaling near both transitions (Fig. \ref{fig2}b), $P\propto|I-I_C|^{1/2}$, where $I_C$ is the current at the transition point. This scaling describes the emitted power and is completely distinct from the square-root eigenvalue splitting usually considered in the EP literature \cite{bai2023nonlinear, bai2024observation, zheng2025noise}. While the linear eigenvalue spectrum predicts the location of the near-EP non-lasing region (Fig. \ref{fig1}f), conventional laser theory with cubic gain saturation predicts a linear power dependence near the lasing threshold, whereas a square-root dependence is observed experimentally. This dependence is reproduced by the nonlinear coupled-laser model (Supplementary Section~\ref{sec:sqrt}, Supplementary Fig.~\ref{fig:sqrt}), indicating that it originates from the nonlinear saturation of the coupled lasing modes rather than from the square-root eigenvalue splitting of the linear system.

The near-EP lasing transition is also accompanied by a reorganization of the multimode dynamics. Despite the presence of several tens of longitudinal modes within the gain spectrum (Fig. \ref{fig1}e), the laser exhibits a region of single-mode operation immediately after returning to lasing (Fig. \ref{fig2}c). This behavior is further resolved in Fig. \ref{fig2}d, which compares the measured and calculated optical spectra as the system is tuned away from the EP. Within the single-mode region, one dominant mode suppresses the competing longitudinal modes, resulting in a side-mode suppression ratio of approximately 25 dB. As the injection current is increased further, other longitudinal modes begin to lase, and the system returns to conventional multimode operation.

As shown in Fig. \ref{fig2}e, the selected mode lies about 10 nm from the material gain maximum; the nonlinear multimode simulation likewise selects an off-peak mode. The EP-modified linear gain profile favors emission away from the material gain maximum, but does not reproduce the strong suppression of competing modes observed experimentally. This demonstrates that the anomalous single-mode lasing arises from the combination of non-Hermitian spectral selection and nonlinear multimode competition, and is distinct from the single-mode lasing enabled by the EP-induced modification of modal lasing thresholds \cite{liertzer2012pump, hodaei2014parity, feng2014single, hodaei2016single}. The role of inter-cavity coupling is further confirmed by numerical simulations in which switching off the coupling restores multimode lasing, even when the pumping strength is reduced to account for the lower lasing threshold (Supplementary Fig.~\ref{fig:quench}).

\section*{Neuron-like spiking near the EP}

Near the EP, the temporal dynamics of the laser also change. In particular, the combination of linear evanescent coupling, nonlinear gain saturation, and nonlinear carrier-mediated coupling can give rise to novel dynamical states that result from the simultaneous instability of the two stationary solutions. To investigate these states, we measured the time-resolved output power of the laser while sweeping the injection current through the vicinity of the EP. As shown in Fig. \ref{fig3}a, the laser goes through a series of transitions: from continuous wave (CW) lasing to the near-EP non-lasing regime, followed by a regime of intensity spiking before returning to the CW regime away from the EP.  The emergence of this spiking regime reveals a dynamical instability near the reentrant lasing transition that is not apparent from the time-averaged L-I characteristic shown in Fig. \ref{fig2}a,b. 

To understand the origin of the spiking dynamics, we analyze the stability eigenvalues of the two stationary solutions (Off and CW) of the nonlinear coupled-laser model. Figure \ref{fig3}b shows the calculated bifurcation diagram (top) and the corresponding Bogoliubov-de Gennes eigenvalues $\omega_{\textrm{BdG}}$: a negative imaginary part of this eigenvalue indicates that the solution is stable, while a positive imaginary part indicates instability. The analysis reveals a region in which neither the Off nor the CW solution is stable, which is accompanied by a large power variation in the bifurcation diagram. Numerical simulations within this region exhibit intensity spikes (Fig. \ref{fig3}c) with repetition rates dependent on the detuning from the EP, qualitatively reproducing the experimentally observed behavior.

Experimentally, we observe a similarly strong dependence of the spiking repetition rate on the detuning. The temporal traces measured in the spiking region, shown in Fig. \ref{fig3}d, reveal a progression from isolated to rapidly repeating spikes. As shown in Fig. \ref{fig3}e, the repetition rate increases from approximately 100~Hz to 0.5~MHz as the injection current is tuned away from the EP, spanning nearly four orders of magnitude. The dependence is strongly nonlinear and can be described by a Kramers-type activated-rate fit, $\nu_s = \nu_0 \mathrm{exp}[-b(I_0-I)^p]$, where $b, I_0, \nu_0$ are fitting parameters, with a fitted exponent $p\approx 2.13$, suggesting that stochastic activation contributes to the spiking dynamics \cite{lindner2004effects}. The characteristic pulse shape and peak power remain approximately unchanged across this range, while the inter-spike interval varies dramatically. As in the simulations, the inter-spike intervals (up to ~10 ms) exceed the carrier lifetime ($\approx$1 ns) by several orders of magnitude.

The spiking is likely related to coherence resonance, the emergence of spikes in noise-driven excitable systems \cite{pikovsky1997coherence, dubbeldam1999excitability, giacomelli2000experimental, prucnal2016recent, yelo2022neuronlike}. Reducing the overlap $\Gamma_{AB}$ in the simulations narrows the spiking region until it disappears (Supplementary Fig.~\ref{fig:spikes}), showing that inter-cavity hole burning is essential to the instability.

\begin{figure*}[htbp]
\centering
\includegraphics[width=0.95\textwidth]{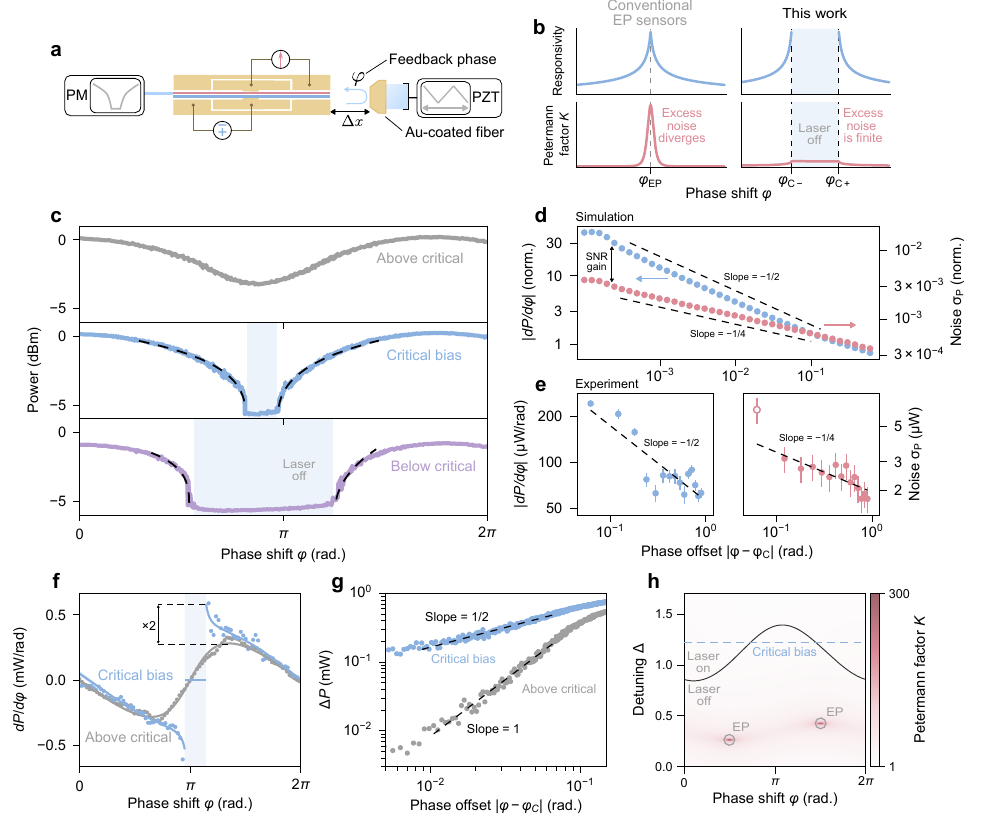}
\caption{\textbf{Nonlinear phase transduction and noise-limited sensing near the EP.}
        \textbf{a}, Experimental sensing configuration. Light reflected from a gold-coated optical fiber provides controlled optical feedback to the laser. The fiber displacement is adjusted using a piezoelectric actuator (PZT), varying the feedback phase, while the laser output power is recorded using a power meter (PM). \textbf{b}, Schematic comparison of the differential responsivity (blue) and Petermann factor $K$ (red) in conventional EP sensing and in the nonlinear critical-point sensing scheme demonstrated in this work. High responsivity is achieved at the critical points ($\varphi_{C\pm}$), whereas the excess noise, which is proportional to the Petermann factor, diverges at the EP ($\varphi_{\textrm{EP}}$). \textbf{c}, Measured optical output power as a function of feedback phase for operation above (top), at (middle), and below (bottom) the critical bias. At the critical bias, the response develops sharp nonlinear features, whereas operation below the critical bias additionally produces ``dead zones" where the laser is not sensitive to the changes in feedback phase. \textbf{d}, Simulated responsivity (blue, left axis) and noise (red, right axis) near the critical point. Responsivity diverges as $|\varphi-\varphi_C|^{-1/2}$, whereas the noise diverges as $|\varphi-\varphi_C|^{-1/4}$, resulting in an enhancement of the single-shot SNR. \textbf{e}, Experimentally measured responsivity and noise, showing that the measured responsivity and output-power fluctuations are consistent with the predicted scaling exponents of $-$1/2 and $-$1/4, respectively. The hollow point is not used in the fit.  \textbf{f}, Measured differential power responsivity at and above the critical bias, showing enhanced local responsivity near the critical point. \textbf{g}, Square-root dependence of the laser response at the critical point when operated at the critical bias (blue) and linear dependence when operated above the critical bias (red). \textbf{h}, Petermann factor as a function of the feedback phase $\varphi$ and detuning $\Delta$, showing that EPs, where the Petermann factor diverges, always lie in the non-lasing region.}\label{fig4}
\end{figure*}

\section*{Nonlinear critical phase sensing}

Conventional EP sensing exploits the square-root splitting of a system's eigenfrequencies in response to an external perturbation, resulting in enhanced responsivity at the EP. However, the Petermann excess noise at the EP cancels out this gain \cite{petermann1979calculated, wiersig2016sensors, langbein2018no, wang2020petermann, loughlin2024exceptional}. Our system enables a different approach: rather than measuring eigenvalue splitting at the EP, we exploit the nonlinear critical response of the emitted optical power at the near-EP critical point. As demonstrated by the square-root light–current characteristic in Fig. \ref{fig2}b, such a transition can provide strongly enhanced differential responsivity to changes in a system parameter. Because this critical point is separated from the EP (Fig. \ref{fig4}b), the enhanced response can in principle be retained without the EP-associated excess noise, thus enabling an improvement in the achievable signal-to-noise ratio (SNR). Moreover, in this configuration, only the optical power needs to be measured, which avoids the more complex spectral measurements required in conventional EP sensing.

To investigate this possibility, we study the response of the laser to controlled optical feedback, whose phase $\varphi$ provides an additional tuning parameter for the coupled-laser system. The experimental configuration is shown in Fig. \ref{fig4}a. Light emitted from one facet of the laser is reflected back into the cavity by a gold-coated optical fiber mounted on a piezoelectric actuator (PZT), while the output power is monitored from the opposite facet. Translating the fiber changes the optical feedback phase, allowing us to probe the nonlinear response under different electrical bias conditions. Fig. \ref{fig4}c shows the measured output power as a function of feedback phase for three operating regimes: above, at, and below the critical bias (corresponding to cavity A injection currents of 163, 162 and 161~mA, respectively). Above the critical bias, the response is approximately sinusoidal, whereas at the critical bias it develops sharp nonlinear features associated with the transition to lasing. Below the critical bias, extended ``dead zones" appear, in which the system is not sensitive to changes in the feedback phase.

The sharp nonlinear features near the critical phases ($\varphi_{C\pm}$) result in enhanced differential responsivity. As shown in Fig. \ref{fig4}f, the measured $|dP/d\varphi|$ is approximately twice that of the above-critical operating regime in the vicinity of the lasing transition. To characterize this enhancement, we examine the output-power variation $\Delta P$ as a function of the phase offset from the critical point, $|\varphi-\varphi_C|$ (Fig. \ref{fig4}g). At the critical bias, the measured response follows a square-root dependence, $\Delta P\propto|\varphi-\varphi_C|^{1/2}$, in contrast to the approximately linear response observed above the critical bias. Consequently, the differential responsivity is expected to scale as $|dP/d\varphi|\propto|\varphi-\varphi_C|^{-1/2}$.

The enhancement of responsivity is not accompanied by an equally strong increase in the output-power noise. Unlike conventional eigenvalue-based EP sensing, where eigenmode nonorthogonality introduces an excess-noise penalty that offsets the responsivity gain \cite{siegman1989excess, siegman1989excess2, wang2020petermann}, our sensing scheme operates at a nearby nonlinear critical point rather than at the spectral EP itself. In this system with external feedback, EPs always lie below the lasing threshold, and the Petermann factor stays finite in the vicinity of the lasing threshold (Fig. \ref{fig4}h). The stochastic dynamics near this critical point yield a weaker noise divergence, $\sigma_P\propto|\varphi-\varphi_C|^{-1/4}$ (Supplementary Information). This scaling is reproduced by numerical simulations (Fig. \ref{fig4}d) and is consistent with the experimentally measured output-power noise (Fig. \ref{fig4}e). Since the responsivity diverges more rapidly than the noise, the corresponding noise-equivalent phase scales as $\Delta\varphi_{\mathrm{NE}}=\frac{\sigma_P}{|dP/d\varphi|}\propto|\varphi-\varphi_C|^{1/4}.$ Thus, within the experimentally accessible critical regime, approaching the lasing transition improves the SNR of a single measurement. 

An important limitation of this enhancement is critical slowing down: as the critical point is approached, the relaxation time of the nonlinear lasing state increases, leading to longer temporal correlations of the output-power fluctuations \cite{wang2026exceptional}. The resulting reduction in the number of statistically independent measurements that can be acquired per unit time means that the single-shot advantage does not translate into an improvement in long-time-averaged sensitivity (Supplementary Section~\ref{sec:sensing}).

\section*{Summary and outlook}

These results demonstrate that the influence of exceptional points in multimode lasers extends beyond the modification of their linear eigenvalue spectra. In the vicinity of an EP, non-Hermitian coupling acts together with nonlinear gain saturation and carrier-mediated interactions to reshape both the stationary lasing states and their dynamical stability. This interplay gives rise to unconventional square-root scaling of the emitted power, anomalous single-mode lasing approximately 10 nm from the gain maximum, and a regime of intensity spiking with repetition rates electrically tunable over nearly four orders of magnitude. 

The distinction between the spectral EP and the nearby nonlinear lasing critical points has a direct consequence for optical phase sensing. Operating near such a critical point rather than at the exact EP lets the phase responsivity outgrow the output-power noise, but critical slowing down restricts this advantage to single-shot measurements.

The underlying physical ingredients are not unique to quantum-dot lasers. Similar phenomena may therefore emerge in other coupled semiconductor lasers and active photonic systems. More broadly, our findings establish electrically driven multimode lasers as a platform for investigating how non-Hermitian coupling shapes collective lasing states and their instabilities, with potential applications in optical sensing, spectral control, and neuromorphic photonics.

\nolinenumbers

\backmatter

\bmhead{Supplementary information}
Additional numerical simulation results are provided in the Supplementary Information.

\bmhead{Acknowledgements}
The authors acknowledge useful discussions with Dr. W. W. Chow and Prof. J. E. Bowers, and the support of the KAUST Core Labs for device fabrication.

\begin{itemize}
\item Funding
This work is funded by the King Abdullah University of Science and Technology (KAUST) under Award No. RFS-TRG2024-6196, ORFS-CRG12-2024-6487, RFS-sTRG2026-7454, ORFS-2026-5874.
\item Competing interests
There are no competing interests to declare.
\item Ethics approval and consent to participate
Not applicable
\item Consent for publication
Not applicable
\item Data availability
Experimental data that support the findings of this study will be available at Zenodo.
\item Materials availability
Not applicable
\item Code availability
Not applicable
\item Author contribution
X.O. designed and fabricated the devices and performed initial device characterization. A.P. performed detailed device characterization with assistance from A.M. and developed the theory and performed numerical simulations with assistance from S.A. Y.W. supervised the project. A.P., X.O. and Y.W. wrote the manuscript.
\end{itemize}

\bigskip

\bibliography{sn-bibliography}

\clearpage

\begin{appendices}

\section*{Methods}

\subsection*{Device fabrication}

The devices are fabricated in a quantum-dot laser platform. The active region consists of 8 layers of InAs quantum dots in an InGaAs dot-in-a-well (DWELL) structure. The fabrication process is described in detail in the Supplementary Information. The lasers emit in the O-band at around 1310 nm. All devices have a fixed length of 1750~$\mu$m, corresponding to an FSR of 24~GHz. Several devices are fabricated with different coupling gaps between the cavities, with all other geometry parameters kept the same.

\subsection*{Experimental characterization}

In all experiments, the devices are placed on a thermo-electrically cooled stage whose temperature is set to 20~$^{\circ}$C and controlled with a stability of 1~mK. Cavity A is electrically pumped with a precision laser diode driver (Newport ILX Lightwave LDX-3220), while cavity B is reverse-biased with a source meter (Keithley 2602B). Laser light is collected either with an anti-reflection (AR)-coated polarization-maintaining (PM) fiber with a spot size diameter of 2.5~$\mu$m (OZ Optics), which allows us to collect light from only one cavity, or with a graded-index multimode lensed fiber (Thorlabs LFM1).

Laser L-I curves (Fig. \ref{fig2}a,b) are recorded using the multimode lensed fiber connected to a power meter (Keysight N7742C). Optical spectra are recorded using the single-mode AR-coated fiber connected to an optical spectrum analyzer (Yokogawa AQ6380). 

The dynamic L-I curve (Fig. \ref{fig3}a) is recorded by applying a ramped electrical signal (with an amplitude of 2~V, corresponding to a current sweep of 40~mA) to the laser diode driver and recording the optical power with a photodetector (DET08CFC) connected to a real-time oscilloscope. The spiking traces (Fig. \ref{fig3}d,e) are recorded with the same setup.

In the sensing experiment, a gold-coated fiber is placed on a piezoelectrically controlled positioner (Thorlabs NanoMax) and aligned to the chip by searching
for a position which makes the output power recorded from the other facet sensitive to the longitudinal position of the gold-coated fiber.

\end{appendices}

\clearpage
\onecolumn
\setcounter{secnumdepth}{3}
\setcounter{section}{0}
\setcounter{figure}{0}
\setcounter{table}{0}
\setcounter{equation}{0}
\renewcommand{\thesection}{S\arabic{section}}
\renewcommand{\thefigure}{S\arabic{figure}}
\renewcommand{\thetable}{S\arabic{table}}
\renewcommand{\theequation}{S\arabic{equation}}
\providecommand{\theHsection}{}\renewcommand{\theHsection}{S\arabic{section}}
\providecommand{\theHfigure}{}\renewcommand{\theHfigure}{S\arabic{figure}}
\providecommand{\theHtable}{}\renewcommand{\theHtable}{S\arabic{table}}
\providecommand{\theHequation}{}\renewcommand{\theHequation}{S\arabic{equation}}

\begin{center}
{\LARGE\bfseries Supplementary Information}\\[8pt]
{\large for ``Exceptional points reshape nonlinear dynamics in multimode semiconductor lasers''}\\[8pt]
Artem Prokoshin, Xiangpeng Ou, Saud Alabdulal, Aram Mkrtchyan, Yating Wan
\end{center}
\bigskip

\section{Device fabrication and characterization}
\subsection{Fabrication process}

The active region consists of 8 layers of InAs QDs, which are buried in an InGaAs dot-in-a-well (DWELL) structure. Detailed information about the epi-structure is summarized in Table S1. The fabrication began with the deposition via sputtering and lift-off of the p-contact metal stack (Ti/Pt/Au: 20/50/350 nm) on the as-grown epitaxial wafer. A 300 nm-thick SiO$_2$ layer was deposited via plasma-enhanced chemical vapor deposition (PECVD) to serve as the initial dielectric layer. The first mesa etch was performed using inductively coupled plasma (ICP) etching on an Oxford Cobra 300 system, with an etch depth of 1.6 µm—approximately 200 nm above the QD active region—to define the shallow mesa.
Subsequently, a second layer of SiO$_2$ was deposited to provide additional sidewall protection. The deep mesa etch was then carried out to a depth of ~3.8 µm to reach the n-type GaAs contact layer, ensuring effective current injection. All lithography steps, including p-contact patterning, mesa definition, via formation, and probe metal patterning, were carried out using a Heidelberg DWL66+ laser direct writer.
The n-contact metal stack (Ni/Ge/Au/Ni/Au: 5/20/100/20/200 nm) was deposited using e-beam evaporation, followed by thermal annealing at 380 °C in an $N_2$ atmosphere for 30 seconds to form a low-resistance ohmic contact to the n-GaAs. Following this, the devices were passivated with an additional SiO$_2$ layer to protect sidewalls and minimize surface recombination. Contact vias were opened by lithography and etching to expose both p- and n-contact regions. Finally, thick probe pads (Ti/Au: 20/800 nm) were deposited to facilitate wire bonding and probing.
This two-step etch approach, combined with precise alignment and multilayer dielectric protection, enabled robust electrical isolation and high-quality contact formation across the processed laser chips. Afterward, the laser facets were formed by cleaving with no facet coating applied to the surface.

\begin{figure}[htbp]
    \centering
    \includegraphics[width=0.9\linewidth]{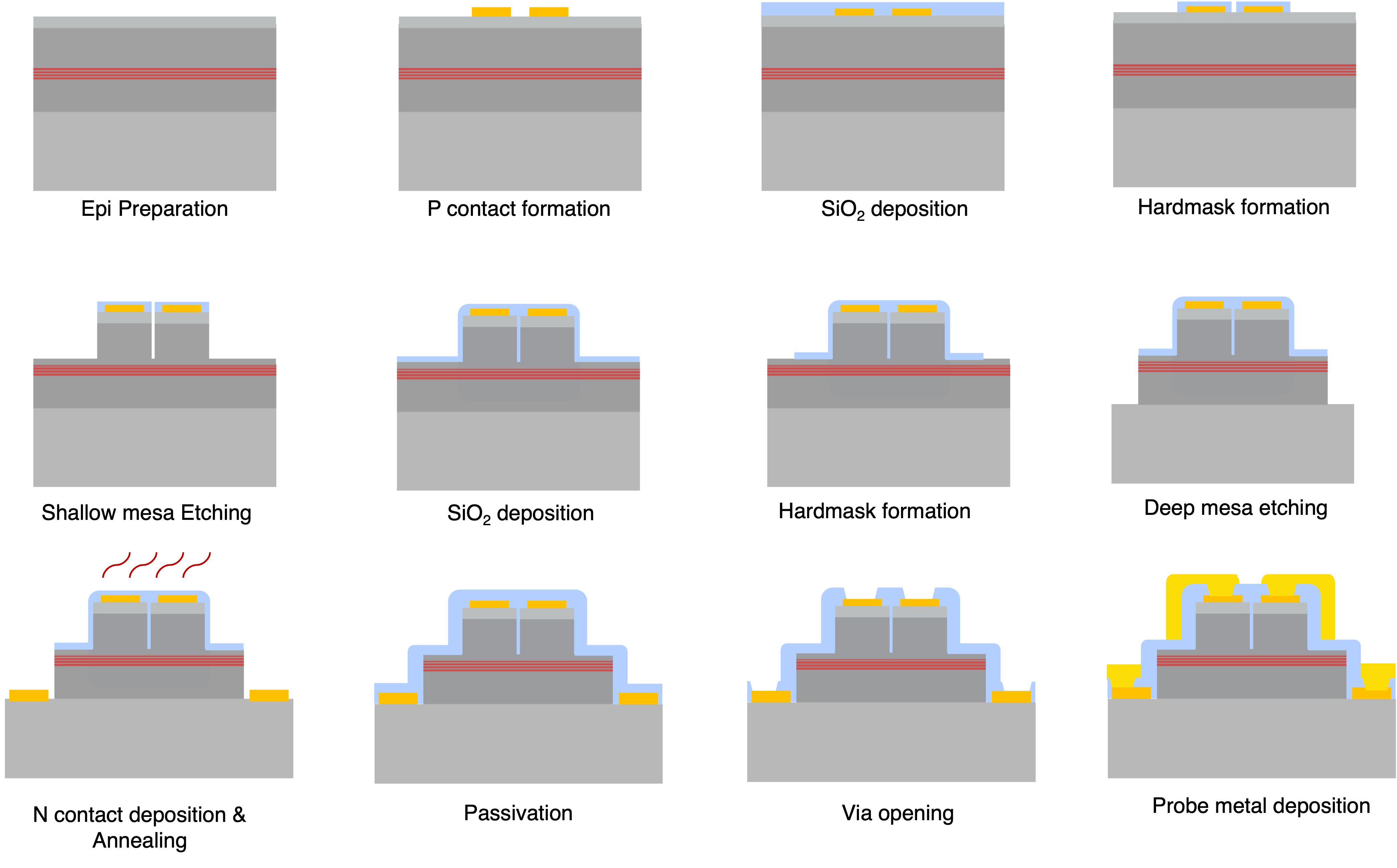}
    \caption{\textbf{Process flow of EP laser.} Illustration of the fabrication steps, including metal deposition, lithography, and etching procedures.}
    \label{fig:fab}
\end{figure}

\begin{table*}
\centering

\label{tab:epi-structure}
\renewcommand{\arraystretch}{1.2}
\begin{tabular}{|c|l|c|l|l|}
\hline
\textbf{Layer} & \textbf{Material} & \textbf{Thickness (nm)} & \textbf{Doping (cm$^{-3}$)} & \textbf{Function} \\
\hline
1  & p-GaAs               & 100         & $2\times10^{19}$       & P-contact \\
2  & p-GaAs               & 300         & $1.4\times10^{19}$     & P-contact \\
3  & p-Al$_x$Ga$_{1-x}$As & 20          & $1.4\times10^{19}$     & Grading\\
4  & p-Al$_x$Ga$_{1-x}$As & 1000        & $7\times10^{17}$       & P-cladding \\
5  & p-Al$_x$Ga$_{1-x}$As & 400         & $4.2\times10^{17}$     & P-cladding \\
6  & p-Al$_x$Ga$_{1-x}$As & 20          & $4.2\times10^{17}$     & Grading \\
7  & GaAs                 & 20          & UID                        & Waveguide \\
8  & GaAs barrier (SRL)   & 40 (×8)  & partly p-doped             & Barrier \\
9  & InAs QDs             &             & None                        & Quantum Dots  \\
10 & GaAs         & 60          & UID                        & Waveguide \\
11 & n-Al$_x$Ga$_{1-x}$As & 20          & $6\times10^{17}$       & Grading \\
12 & n-Al$_x$Ga$_{1-x}$As & 1400        & $6\times10^{17}$       & N-cladding \\
13 & n-Al$_x$Ga$_{1-x}$As & 20          & $6\times10^{17}$       & Grading \\
14 & n-GaAs               & 300         & $1\times10^{18}$       & N-contact \\
15 & n-GaAs Substrate     &       & $1\sim1.5\times10^{18}$ & Substrate \\
\hline
\end{tabular}\\
\textbf{Table S1.} \textbf{Epitaxial structure of InAs/GaAs QD laser.} In layers 8 and 9, 40 nm is the total thickness of the barrier layer and the QD layer; the layer is repeated 8 times. UID, unintentionally doped.
\end{table*}

\subsection{Laser parameter extraction}
\begin{figure}
    \centering
    \includegraphics[width=0.9\linewidth]{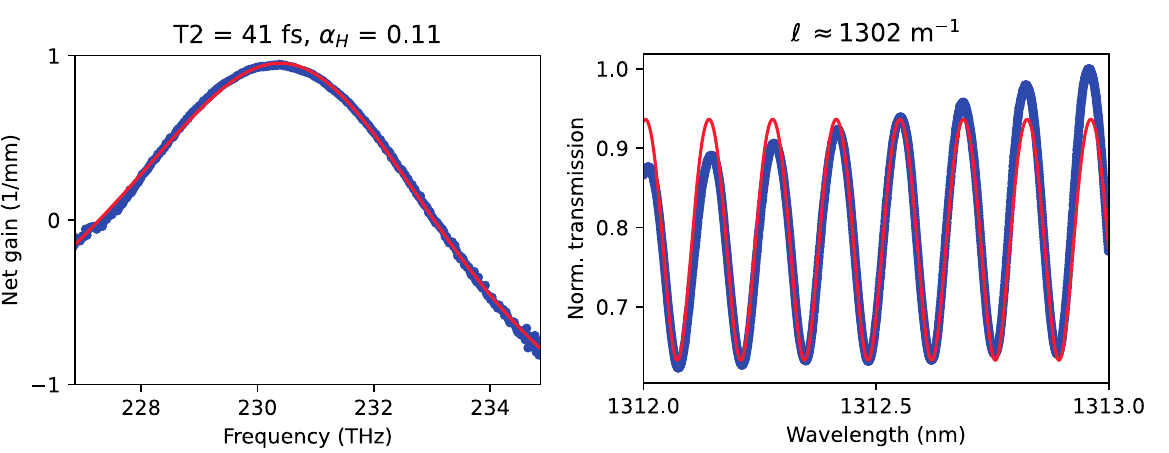}
    \caption{\textbf{Extraction of laser parameters.} Left: The sub-threshold gain spectrum (blue) is fitted to Eq. \ref{eqs1} and the parameters are extracted from the fit (red). Right: The transmission spectrum of the cavity (blue) is fitted to a formula for the transmission of a lossy Fabry-P\'erot cavity, and the propagation loss is extracted from the fit (red), assuming the mirror reflectivities are equal to 0.3.}
    \label{fig:characterization}
\end{figure}

In order to perform numerical simulations, we need to extract three laser parameters: propagation loss $\ell$, linewidth enhancement factor $\alpha_H$, and the decoherence time $T_2$ which is needed to calculate the third-order coefficients in the multimode model below, and to set the gain bandwidth in the time-domain model. The linewidth enhancement factor $\alpha_H$ and decoherence time $T_2$ are extracted simultaneously from the gain spectrum, which is measured using the sub-threshold amplified spontaneous emission (ASE) method. The gain spectrum is fitted as:
\begin{equation}\label{eqs1}
    g(\omega)= \textrm{Re} \left[ g_0 \frac{\left( 1+i\alpha_H \right)^2}{1+i(\omega-\omega_0) T_2} \right]
\end{equation}
and the two parameters are extracted from the fit. Figure \ref{fig:characterization} shows the experimental data (blue points) and the fitted curve (red line), from which we extract $\alpha_H = 0.11$ and $T_2=41$ fs. 

The propagation loss is extracted by measuring the transmission spectrum of the cold cavity (no injection current) and fitting to the formula for the transmission coefficient of a lossy Fabry-Perot cavity, assuming the mirror reflectivity to be 30\%. The measured transmission spectrum around the single-mode lasing wavelength is shown in Fig. \ref{fig:characterization} (blue line) along with the fitting curve (red line). We find the propagation loss to be equal to $\ell\approx 1302$ m$^{-1}$.

\clearpage

\section{T-matrix of the system}

In this section, we derive the T-matrix for the system of two evanescently-coupled Fabry-Perot (FP) lasers. First, consider a system of two evanescently-coupled waveguides of equal length $L$ with no loss or gain, with individual propagation constants $k_A$ and $k_B$, and with coupling strength per unit length $\kappa$. The equations governing the propagation in this system are:
\begin{gather}
    \frac{dA}{dz} = i k_A A +i\kappa B \\ 
    \frac{dB}{dz} = i k_B B +i\kappa A
\end{gather}
Or equivalently:
\begin{equation}
    \frac{d}{dz}\begin{bmatrix}A\\
B
\end{bmatrix}=i\begin{bmatrix}k_{A} & \kappa\\
\kappa & k_{B}
\end{bmatrix}\begin{bmatrix}A\\
B
\end{bmatrix}=iM\begin{bmatrix}A\\
B
\end{bmatrix}
\end{equation}

To find the propagator $U(z)$ satisfying $A(z)=U(z)A(0)$ we compute the matrix exponential:
\begin{equation}
    U(z)=e^{iMz}
\end{equation}

After introducing $k_+=(k_A+k_B)/2$, $k_- = (k_A-k_B)/2$, $\gamma^2 = \kappa^2 + k_-^2$, we get:
\begin{equation}
    \begin{split}
                e^{iMz}=e^{ik_+z} \left( cos(\gamma z) + i\frac{k_-\sigma_z+\kappa\sigma_x}{\gamma} sin(\gamma z) \right) = \\ e^{ik_{+}z}\begin{bmatrix}cos(\gamma z)+i\frac{k_{-}}{\gamma}sin(\gamma z) & i\frac{\kappa}{\gamma}sin(\gamma z)\\
        i\frac{\kappa}{\gamma}sin(\gamma z) & cos(\gamma z)-i\frac{k_{-}}{\gamma}sin(\gamma z)
        \end{bmatrix}=\begin{bmatrix}U_{11} & U_{12}\\
        U_{12} & U_{22}
        \end{bmatrix}
\end{split}
\end{equation}

The T-matrix of the system after a roundtrip is given by:
\begin{equation}
    T=U(2L)=e^{2ik_{+}L}\begin{bmatrix}cos(2\gamma L)+i\frac{k_{-}}{\gamma}sin(2\gamma L) & i\frac{\kappa}{\gamma}sin(2\gamma L)\\
        i\frac{\kappa}{\gamma}sin(2\gamma L) & cos(2\gamma L)-i\frac{k_{-}}{\gamma}sin(2\gamma L)
        \end{bmatrix}
\end{equation}

The fraction of power coupled into the other waveguide after a roundtrip is thus equal to $\frac{\kappa^2}{\gamma^2}sin^2(2\gamma L)$. Importantly, if the propagation constants $k_A$ and $k_B$ are not equal, the power transfer between the cavities will decrease because $\gamma$ increases with increasing $(k_A-k_B)^2$.

\clearpage

\section{Multimode theory}

In this section, we outline the derivation of the multimode laser model used to obtain results in Fig. 2 of the main text. The model is based on the standard Maxwell-Bloch equations, and in particular on the approach of Lamb \cite{SI:lamb1964theory}, where the lasing field is decomposed into a superposition of modal fields corresponding to the longitudinal modes of the laser. We start with a derivation for one cavity; the starting equations are:

\begin{equation} \label{MB1}
    \frac{\partial^2 E}{\partial z^2} - \frac{n^2}{c^2} \frac{\partial^2 E}{\partial t^2} = \frac{1}{c^2 \epsilon_0} \frac{\partial^2}{\partial t^2} \left(P + P^* \right)
\end{equation}

\begin{equation}
    \frac{\partial P}{\partial t} = \left(i\omega_0 - \frac{1}{T_2} \right)P + \frac{i\mu}{\hbar} (1+i\alpha_H)^2 EN
\end{equation}

\begin{equation} \label{MB3}
    \frac{\partial N}{\partial t} = J - \frac{N}{T_1} +\frac{i\mu}{\hbar} E(P - P^*) 
\end{equation}

where $E$ is the electric field of the laser, $P$ is the polarization of the gain medium, $N$ is the carrier density, $n$ is the refractive index of the medium, $\omega_0$ is the transition frequency, $T_2$ is the polarization dephasing time, $T_1$ is the carrier lifetime, $\mu$ is the dipole moment of the transition, $J$ is the injection current, and $\alpha_H$ is the linewidth enhancement factor (LEF).

The longitudinal part of the electric field of the laser is represented as:
\begin{equation}
    E(z,t) = \frac{1}{2} \sum_n e^{i\omega_nt} E_n(t)  U_n(z) + \mathrm{c.c.}
\end{equation}
The field is thus expanded into a superposition of longitudinal modes, labeled by index $n$, with corresponding modal frequencies $\omega_n$, and with spatial profiles $U_n(z)$. The spatial profiles are assumed to be defined by the laser cavity geometry and known a priori. The equations that we obtain will thus only describe the evolution of the mode amplitudes $E_n(t)$ as a function of time. Note that, in contrast to Lamb's derivation, we treat the mode amplitudes as complex quantities to simplify the derivations. Thus, the frequencies $\omega_n$ are treated as the cold-cavity resonance frequencies, and the final lasing frequencies (affected by nonlinear effects) are equal to $\omega_n + d(\mathrm{arg}(E_n))/dt$.

We start by expanding the polarization up to first order into a superposition of modal polarizations with amplitudes $p_n(t)$ and the same mode profiles $U_n(z)$:
\begin{equation}
    P^{(1)}(z,t) = \frac{1}{2} \sum_n e^{i\omega_nt} p_n^{(1)}(t)  U_n(z)
\end{equation}
From the carrier equation, we obtain the zeroth-order expression for the carrier density:
\begin{equation}
    N^{(0)} = JT_1
\end{equation}
Substituting $N^{(0)}$, $P^{(1)}(z,t)$ and $E(z,t)$ into the Maxwell-Bloch equations and performing the slowly-varying amplitude approximation, we obtain the following equations. First of all, the spatial modes $U_n(z)$ satisfy:
\begin{equation}
    \frac{d^2U_n}{dz^2}+\frac{n_r^2\omega_n^2}{c^2}U_n=0
\end{equation}
where we relabeled the refractive index as $n_r$ to avoid a naming conflict with the mode number. The electric field modes satisfy:
\begin{equation}\label{Lamb_E_1}
    \frac{\partial E_n}{\partial t} = -\frac{i\omega_n}{2\epsilon_0n_r^2} p_n
\end{equation}
where $p_n$ is the total polarization (sum of the first-order contribution $p_n^{(1)}$ and the third-order contribution $p_n^{(3)}$ derived below). The first-order polarization satisfies:
\begin{equation}
    \frac{\partial p_n^{(1)}}{\partial t} = -\left(i(\omega_n-\omega_0)+\frac{1}{T_2}\right)p_n^{(1)} + \frac{i\mu JT_1}{\hbar} (1+i\alpha_H)^2 E_n
\end{equation}

Following Lamb, we formally integrate the polarization equation, assuming that $p(0)=0$ and $t \gg T_2$, we get:
\begin{equation}
    p_n^{(1)}=i\frac{\mu JT_1 T_2}{\hbar} \mathcal{D}_2(\omega_n-\omega_0)(1+i\alpha_H)^2E_n
\end{equation}
where we define the Lorentzian function, which will be used often in this section:
\begin{equation}
    \mathcal{D}_n(x)=\frac{1}{1+ixT_n}
\end{equation}
where $T_n$ can correspond to either $T_1$ or $T_2$. Now we have to account for the fact that the center of the gain spectrum is shifted to a new position $\omega_p$ because of the linewidth enhancement factor, given by $\omega_p=\omega_0 + \alpha_H/T_2$. With this, we rewrite the denominator of the Lorentzian function as:
\begin{equation}
    1+i(\omega_n-\omega_0)T_2\to 1+i\alpha_H+i(\omega_n-\omega_p)T_2 = (1+i\alpha_H)(1+i(\omega_n-\omega_p)\tilde{T}_2)
\end{equation}
where $\tilde{T}_2=T_2/(1+i\alpha_H)$. We define the modified Lorentzian function:
\begin{equation}
    \tilde{\mathcal{D}}_2(x)= \frac{1}{1+ix\tilde{T}_2}
\end{equation}
The first-order polarization can thus be rewritten in a more familiar form with only a $(1+i\alpha_H)$ factor:
\begin{equation}
    p_n^{(1)}=i\frac{\mu JT_1 T_2}{\hbar} \tilde{\mathcal{D}}_2(\omega_n-\omega_p)(1+i\alpha_H)E_n
\end{equation}

Given these results, we can obtain the second-order carrier density $N^{(2)}$ by plugging in the $p_n^{(1)}$ into  the carrier equation. Repeating the above procedure, we obtain:
\begin{equation}
    \begin{split}
        N^{(2)} = -\frac{J\mu^2T_1^2T_2}{4\hbar^2} \sum_{jk} \mathcal{D}_1(\omega_k-\omega_j) \left[ (1+i\alpha_H) \tilde{\mathcal{D}}_2(\omega_k-\omega_p) + (1-i\alpha_H)\tilde{\mathcal{D}}_2^*(\omega_j-\omega_p) \right] \times \\ 
        E_j^*E_kU_j^*U_k e^{i(\omega_k-\omega_j)t}
    \end{split}
\end{equation}
Finally using this result to obtain the third-order polarization $P^{(3)}$:
\begin{equation}
    \begin{split}
        P^{(3)}(z,t)=-\frac{i\mu^3JT_1^2 T_2^2}{8\hbar^3}(1+i\alpha_H) \sum_{ijk} \tilde{\mathcal{D}_2}(\omega_i-\omega_j+\omega_k-\omega_p) \mathcal{D}_1(\omega_k-\omega_j) \times \\ 
        \left[ (1+i\alpha_H) \tilde{\mathcal{D}}_2(\omega_k-\omega_p) + (1-i\alpha_H)\tilde{\mathcal{D}}_2^*(\omega_j-\omega_p) \right] \times E_iE_j^*E_k U_iU_j^*U_k e^{i(\omega_i-\omega_j+\omega_k)t}
    \end{split}    
\end{equation}
This is the expression for the full third-order polarization; obtaining the $n$-th component involves calculating the overlap integral in $z$ with the mode profile $U_n$, which is of the form:
\begin{equation}
    \Gamma_{nijk} = \frac{\int dz U_n^*U_iU_j^*U_k}{\int dz |U_n|^2}
\end{equation}
This overlap integral is where spatial hole burning is accounted for. For a Fabry-P\'erot cavity it is equal to:
\begin{equation}
    \Gamma_{nijk} = \frac{1 + \delta_{ij} + \delta_{jk}}{4}
\end{equation}

Finally, we plug the first- and third-order polarization into Eq. \eqref{Lamb_E_1} to obtain the general form of the Lamb laser theory:

\begin{equation}
    \frac{\partial E_n}{\partial t} = (g_n-\ell)E_n - \sum_{ijk}K_{nijk}E_iE_j^*E_ke^{i(\omega_i-\omega_j+\omega_k-\omega_n)t}
\end{equation}

where we artificially added a loss term $\ell$. The linear gain coefficient is:
\begin{equation}
    g_n=\frac{J\mu T_1 T_2 \omega_n}{2 \hbar \epsilon_0 n_r^2} \tilde{\mathcal{D}}_2(\omega_n-\omega_p) (1+i\alpha_H)
\end{equation}
and the nonlinear coupling tensor is:
\begin{equation}
    \begin{split}
        K_{nijk} = \frac{J \mu^3T_1^2 T_2^2 \omega_n}{16 \epsilon_0 n_r^2 \hbar^3} (1+i\alpha_H) \Gamma_{nijk} \tilde{\mathcal{D}}_2(\omega_i-\omega_j+\omega_k-\omega_p) \mathcal{D}_1(\omega_k-\omega_j) \times \\ 
        \left[ (1+i\alpha_H) \tilde{\mathcal{D}}_2(\omega_k-\omega_p) + (1-i\alpha_H)\tilde{\mathcal{D}}_2^*(\omega_j-\omega_p) \right] \delta_{n+j,i+k}
    \end{split}
\end{equation}
Where the last Kronecker delta indicates the fact that we only keep modes with $n=i-j+k$.

To clean up the coefficients, we define (assume $\omega_n\approx\omega_0$, that is, the comb width is much smaller than the central frequency):
\begin{gather}
    \gamma_0 = \frac{\mu T_1 T_2 \omega_0}{2\hbar \epsilon_0 n_r^2} \\ 
    I_s^{-1} = \frac{\mu^2 T_1 T_2}{8\hbar^2}
\end{gather}
where $I_s$ is the characteristic intensity. Since we do not artificially add any nonlinear terms (in particular a Kerr nonlinearity), we are free to normalize the electric fields so that $I_s=1$. The normalized single-cavity model is thus:

\begin{gather}
    \partial_tE_n=(g_n-\ell)E_n - \sum_{ijk}K_{nijk}E_iE_j^*E_ke^{i(\omega_i-\omega_j+\omega_k-\omega_n)t} \\
    g_n=J\ell \tilde{\mathcal{D}}_2(\omega_n-\omega_p)(1+i\alpha_H) \\ 
    \begin{split}
        K_{nijk} = J \ell (1+i\alpha_H)\Gamma_{nijk} \tilde{\mathcal{D}}_2(\omega_i-\omega_j+\omega_k-\omega_p) \mathcal{D}_1(\omega_k-\omega_j) \times \\ 
        \left[ (1+i\alpha_H)\tilde{\mathcal{D}}_2(\omega_k-\omega_p) + (1-i\alpha_H)\tilde{\mathcal{D}}_2^*(\omega_j-\omega_p) \right] \delta_{n+j,i+k}
    \end{split}
\end{gather}

We now consider a two-cavity model with two cavities, A and B. The system is described in terms of the longitudinal mode amplitudes of each cavity, $A_n$ and $B_n$, each described by the Lamb model. The two sets of modes are coupled via an evanescent coupling term with coupling strength $\kappa$, and importantly, we account for the refractive-index detuning $\Delta$ between the cavities. The resulting equations are:

\begin{gather}
    \partial_t A_n = (g^A_n-\ell+i\Delta)A_n + i\kappa B_n - \sum_{ijk} K_{nijk}^A A_i A_j^* A_k \\
    \partial_t B_n = (g^B_n-\ell)B_n + i\kappa A_n - \sum_{ijk} K_{nijk}^B B_i B_j^* B_k
\end{gather}

where the cavity-dependent coefficients are:

\begin{gather}
    g_n^{A/B}=J_{A/B}\ell \tilde{\mathcal{D}}_2(\omega_n-\omega_p)(1+i\alpha_H) \\ 
    \begin{split}
        K_{nijk}^{A/B} = J_{A/B} \ell (1+i\alpha_H)\Gamma_{nijk} \tilde{\mathcal{D}}_2(\omega_i-\omega_j+\omega_k-\omega_p) \mathcal{D}_1(\omega_k-\omega_j) \times \\ 
        \left[ (1+i\alpha_H)\tilde{\mathcal{D}}_2(\omega_k-\omega_p) + (1-i\alpha_H)\tilde{\mathcal{D}}_2^*(\omega_j-\omega_p) \right] \delta_{n+j,i+k}
    \end{split}
\end{gather}

Note that the coupling strength $\kappa$ here is the coupling per roundtrip. 

This model is used to obtain the results in Fig. 2 of the main text, namely, the nonlinear simulations. 

\subsection{Necessity of coupling for single-mode lasing}

\begin{figure}
    \centering
    \includegraphics[width=0.95\linewidth]{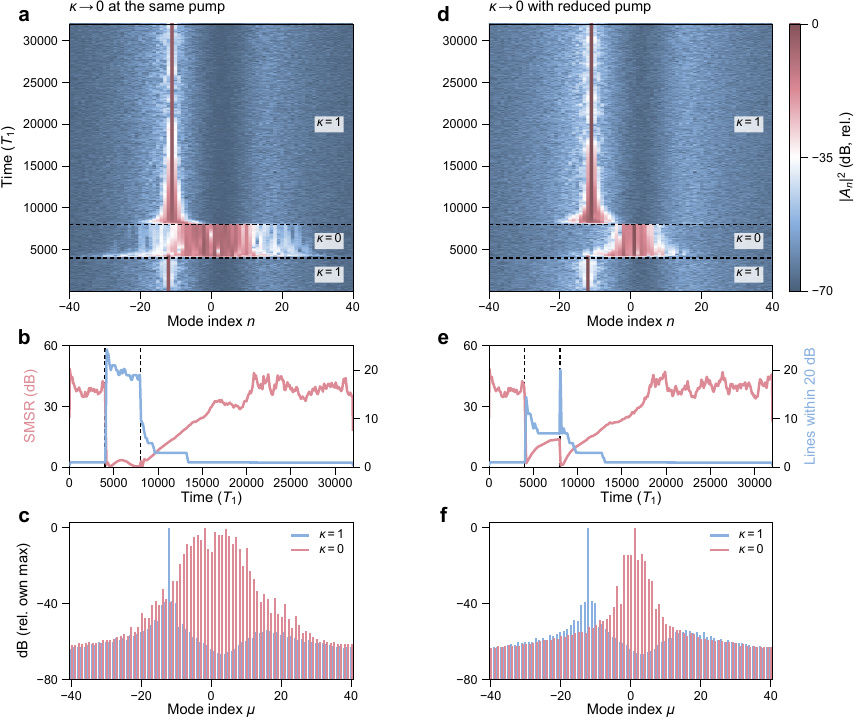}
    \caption{\textbf{Coupling-dependent spectral dynamics.} \textbf{a-c}, Quenching simulation with the pumping strength kept constant. \textbf{a}, Spectrogram of the simulation. The near-EP coupled laser starts in a single-mode regime. When the coupling is turned off, it goes into multimode lasing, with single-mode lasing recovered after turning the coupling back on. \textbf{b}, Side-mode suppression ratio (red, left axis) and number of lasing modes within $20$~dB (blue, right axis). \textbf{c}, Spectra of the coupled and uncoupled cases. \textbf{d-f}, The same, but with pumping strength reduced when the coupling is turned off. }
    \label{fig:quench}
\end{figure}

Here we show that the single-mode lasing region appears because of the coupling, and that the same cannot be observed without coupling. As shown in Fig. \ref{fig:quench}a-c, we perform a quenching simulation, starting with $\kappa=1$ and turning off the coupling ($\kappa=0$) after running the simulation for some time. With coupling, the laser is in a single-mode lasing regime with SMSR $>30$~dB. When the coupling is turned off, the laser immediately enters a multimode regime with several tens of lasing modes. When the coupling is turned back on, single-mode lasing is recovered. 

Since coupling to a lossy cavity increases the effective lasing threshold, we also perform a simulation where the pump is reduced to $G_A=1.02$ when the coupling is turned off, as shown in Fig. \ref{fig:quench}d-f. In this case the resulting $\kappa=0$ spectrum is narrower, however it is not single-mode, with approximately $10$ lasing modes.

\clearpage

\section{Spatiotemporal model}\label{sec:spatiotemporal}
In this section, we derive the spatiotemporal (time-domain) model. Again, we describe the electric field dynamics in the cavity basis, that is, using transverse modes of individual (isolated) waveguides. We consider a system of two coupled cavities with their corresponding transverse mode profiles, $\psi_A(x,y)$ and $\psi_B(x,y)$. The mode profile $\psi_A$ is calculated by solving the corresponding Helmholtz equation in the absence of cavity B, and the mode profile $\psi_B$ is calculated in the absence of cavity A.

Each mode is characterized by its wavevector $k_i$, which is related to its effective refractive index as $k_i=2\pi n_{\mathrm{eff}}^i/\lambda_0$, where $\lambda_0$ is the central wavelength. The longitudinal (coordinate $z$ along the propagation direction) and temporal (time variable $t$) dependence of $E$ and $P$ is described in the traveling-wave formalism: the field corresponding to each transverse mode is a superposition of a forward- and a backward-traveling wave, denoted by $+$ and $-$ respectively, namely, $A_\pm$ and $B_\pm$ for the electric field in cavity $A$ and $B$, and $p_\pm^A$ and $p_\pm^B$ for the corresponding polarization. The carrier density expansion will have three groups of terms: the constant contributions $n_0^A$ and $n_0^B$, the carrier gratings due to the interaction of forward- and backward-traveling waves, corresponding to conventional spatial hole burning (SHB) $n_2^A$ and $n_2^B$ and finally, the inter-waveguide carrier grating $n_{AB}$. The general form of the expansions is given below:

\begin{equation}
    \begin{split}
         E(x,y,z,t)=\frac{1}{2}  \psi_A(x,y) \left[ A_+(z,t) e^{i(\omega_0 t - k_Az)} + A_-(z,t)e^{i(\omega_0t+k_Az)} \right] + \mathrm{c.c.} \\ 
         + \frac{1}{2}  \psi_B(x,y) \left[ B_+(z,t) e^{i(\omega_0 t - k_Bz)} + B_-(z,t)e^{i(\omega_0t+k_Bz)} \right] + \mathrm{c.c.} 
    \end{split}
\end{equation}

\begin{equation}
    \begin{split}
        P(x,y,z,t) =  \psi_A(x,y) \left[ p_+^A e^{i(\omega_0 t - k_Az)} + p_-^A e^{i(\omega_0t+k_Az)}  \right] \\
        + \psi_B(x,y) \left[ p_+^B e^{i(\omega_0 t - k_Bz)} + p_-^B e^{i(\omega_0t+k_Bz)}  \right]
    \end{split}
\end{equation}

\begin{equation}
    \begin{split}
        N(x,y,z,t) = |\psi_A(x,y)|^2 n_0^A (z,t) + |\psi_B(x,y)|^2 n_0^B (z,t) \\ 
        + |\psi_A(x,y)|^2 \left[ n_2^A e^{-2ik_Az} + \mathrm{c.c.} \right] + |\psi_B(x,y)|^2 \left[ n_2^B e^{-2ik_Bz} + \mathrm{c.c.} \right] +\\ 
        + \left[ \psi_A(x,y) \psi_B^*(x,y) n_{AB}(z,t) e^{-i(k_A-k_B)z} + \mathrm{c.c.} \right]
    \end{split}
\end{equation}

The inter-cavity carrier grating $n_{AB}$ accounts for inter-cavity spatial hole burning, that is, the fact that the evanescent field in one waveguide can saturate the gain in the other waveguide. After performing mode projections and eliminating the polarization equations assuming that $T_2$ is shorter than any other timescale in the system, we obtain the following laser equations:

\begin{gather} \label{MB_classB1}
    \begin{split}
        \frac{1}{v_A}\frac{\partial A_+}{\partial t} + \frac{\partial A_+}{\partial z} = g_0'(1+i\alpha_H) \left( n_0^A[A_+ - \tilde{T_2} \frac{\partial A_+}{\partial t} + \tilde{T_2}^2\frac{\partial^2A_+}{\partial t^2}] + [n_2^A A_- - \tilde{T_2}(n_2^A \frac{\partial A_-}{\partial t} + \frac{\partial n_2^A}{\partial t}A_-)] + \Gamma_{AB} n_{AB} B_+ \right) \\
            - \ell' A_+ + i\kappa' B_+  + i\Delta' A_+ 
    \end{split}\\
    \begin{split}
        \frac{1}{v_A}\frac{\partial A_-}{\partial t} - \frac{\partial A_-}{\partial z} = g_0'(1+i\alpha_H) \left( n_0^A[A_- - \tilde{T_2} \frac{\partial A_-}{\partial t} + \tilde{T_2}^2\frac{\partial^2A_-}{\partial t^2}] + [n_2^{A*} A_+ - \tilde{T_2}(n_2^{A*} \frac{\partial A_+}{\partial t} + \frac{\partial n_2^{A*}}{\partial t}A_+)] + \Gamma_{AB}n_{AB}^*B_- \right) \\ 
            - \ell' A_-  + i\kappa' B_-  + i\Delta' A_-
    \end{split}\\
    \frac{\partial n_0^A}{\partial t} = J_A - \frac{n_0^A}{T_1}(1+\frac{|A_+|^2+|A_-|^2}{I_s}) \\
    \frac{\partial n_2^A}{\partial t} = -\frac{n_2^A}{T_g} - \frac{n_0^A}{T_1}\frac{A_+ A_-^*}{I_s} \\
    \begin{split}
        \frac{1}{v_B}\frac{\partial B_+}{\partial t} + \frac{\partial B_+}{\partial z} = g_0'(1+i\alpha_H) \left( n_0^B[B_+ - \tilde{T_2} \frac{\partial B_+}{\partial t} + \tilde{T_2}^2\frac{\partial^2B_+}{\partial t^2}] + [n_2^B B_- - \tilde{T_2}(n_2^B \frac{\partial B_-}{\partial t} + \frac{\partial n_2^B}{\partial t}B_-)] + \Gamma_{AB} n_{AB}^*A_+ \right) \\
        - \ell' B_+  + i\kappa' A_+ 
    \end{split}\\
    \begin{split}
        \frac{1}{v_B}\frac{\partial B_-}{\partial t} - \frac{\partial B_-}{\partial z} = g_0'(1+i\alpha_H) \left( n_0^B[B_- - \tilde{T_2} \frac{\partial B_-}{\partial t} + \tilde{T_2}^2\frac{\partial^2B_-}{\partial t^2}] + [n_2^{B*} B_+ - \tilde{T_2}(n_2^{B*} \frac{\partial B_+}{\partial t} + \frac{\partial n_2^{B*}}{\partial t}B_+)] + \Gamma_{AB} n_{AB} A_- \right) \\
        - \ell' B_- + i\kappa' A_- 
    \end{split}\\
    \frac{\partial n_0^B}{\partial t} = J_B - \frac{n_0^B}{T_1}(1+\frac{|B_+|^2+|B_-|^2}{I_s}) \\
    \frac{\partial n_2^B}{\partial t} = -\frac{n_2^B}{T_g} - \frac{n_0^B}{T_1}\frac{B_+ B_-^*}{I_s} \\ 
    \label{MB_classB2}
    \frac{\partial n_{AB}}{\partial t} = -\frac{n_{AB}}{T_{AB}} - \frac{1}{I_s T_1} (n_0^A + n_0^B) \left( A_+ B_+^* + A_-^* B_- \right)
\end{gather}

Here, $v_A$ and $v_B$ are the group velocities in cavities A and B assumed to be equal in both cavities, $g_0'$ is the linear gain coefficient, $\ell'$ is the propagation loss, $\kappa'$ is the coupling strength between the two cavities, $\Delta'$ is the detuning coefficient, $n_0^{A/B}$ is the carrier density in cavity A and B respectively, $n_2^{A/B}$ is the respective carrier grating strength, $J_{A/B}$ is the pumping strength, $T_g$ is the SHB grating lifetime, $T_{AB}$ is the inter-cavity grating lifetime, $I_s$ is the saturation intensity, and $\tilde{T_2}=T_2/(1+i\alpha_H)$.
Note that the intermode grating $n_{AB}$ is driven by the product of the $A$ and $B$ fields, meaning that it provides an effectively nonlinear coupling to the field equations. The fields are thus coupled both linearly (through $\kappa$) and nonlinearly (through $n_{AB}$). The interaction strength $\Gamma_{AB}$ is the intensity overlap integral:
\begin{equation}
    \Gamma_{AB} = \int|\psi_A(x,y)|^2|\psi_B(x,y)|^2dxdy
\end{equation}

\subsection{Single-mode model}
To simplify the following calculations, we reduce the model to a single-mode regime, that is, we assume no backward-traveling waves, and we assume the following $t$- and $z$-dependence for the forward-traveling waves:

\begin{gather}
    A_+(z,t)=A(t)e^{i\omega t-ikz} \\ 
    B_+(z,t)=B(t)e^{i\omega t-ikz}
\end{gather}

Thus, we obtain the following equations for the new single-mode amplitudes $A(t)$ and $B(t)$:
\begin{gather}
    \frac{dA}{dt}=\left( g_0 (1+i\alpha_H)n_0^A - \ell + i\Delta \right)A + \left[ i\kappa + g_0(1+i\alpha_H)\Gamma_{AB}n_{AB} \right]B \\
    \frac{dB}{dt}=\left( g_0 (1+i\alpha_H)n_0^B - \ell \right)B + \left[ i\kappa + g_0(1+i\alpha_H)\Gamma_{AB}n_{AB}^* \right]A \\ 
    \frac{dn_0^A}{dt} = J_A - \frac{n_0^A}{T_1}\left( 1+ |A|^2 \right) \\ 
    \frac{dn_0^B}{dt} = J_B - \frac{n_0^B}{T_1}\left( 1+ |B|^2 \right) \\
    \frac{dn_{AB}}{dt} = -\frac{n_{AB}}{T_{AB}} - \frac{n_0^A + n_0^B}{T_1} AB^*
\end{gather}

where $g_0=vg_0'$, $\ell=v\ell'$, $\kappa=v\kappa'$, $\Delta=v\Delta'$, with $v=v_A=v_B$, and we assumed $I_s=1$. This model was used in the main text to investigate spiking dynamics. Note the structure of the equations: the model retains the evanescent coupling through the $i\kappa$ terms, and obtains nonlinear, complex inter-cavity coupling via inter-cavity hole burning via the $\Gamma_{AB}$ terms. It is nonlinear because the equation for $n_{AB}$ is driven by the factor $AB^*$. 

\subsection{Identifying the EP}
The exact EP is a linear effect, and thus it can be identified from a fully linearized system. To this end, we set the carrier densities to their zeroth-order approximations:
\begin{gather}
    n_0^A \to J_AT_1 \equiv G_A \\ 
    n_0^B \to J_BT_1 \equiv G_B \\ 
    n_{AB} \to 0
\end{gather}
Also to simplify calculations, we set $\alpha_H=0$. The resulting dynamical system is then simply:
\begin{gather}
    \frac{dA}{dt}=\left( G_A -\ell + i\Delta \right)A + i\kappa B \\ 
    \frac{dB}{dt} = \left( G_B - \ell \right)B + i\kappa A
\end{gather}
The EP is identified as the point where the two eigenvalues of the system, $\lambda_+$ and $\lambda_-$, become equal. The eigenvalues are given by:

\begin{equation}
    \lambda_{\pm} = \frac{G_A+G_B-2\ell + i\Delta}{2} \pm \sqrt{\left( \frac{G_A-G_B+i\Delta}{2} \right)^2 - \kappa^2}
\end{equation}

At fixed $G_A$ and $G_B$, the EP condition is given by the two equations:
\begin{gather}
    \Delta_{EP} = 0 \\ 
    \kappa_{EP} = \frac{G_A-G_B}{2}
\end{gather}
This defines a point in the two-dimensional parameter space $(\Delta,\kappa)$. From previous work, it is known that the laser will experience reentrant lasing at the EP, that is, it will turn off above the EP, even when it is pumped above threshold \cite{SI:liertzer2012pump}. This is a useful experimental signature for identifying the EP. The condition for the Off region, where the laser will turn off above threshold, is given by the conditions for the real parts of both eigenvalues to be below zero. This gives:

\begin{equation}
    \frac{\kappa^2}{(G_A-\ell)(\ell-G_B)} - \frac{\Delta^2}{(2\ell-G_A-G_B)^2}\ge1
\end{equation}

\begin{figure}
    \centering
    \includegraphics[width=0.9\linewidth]{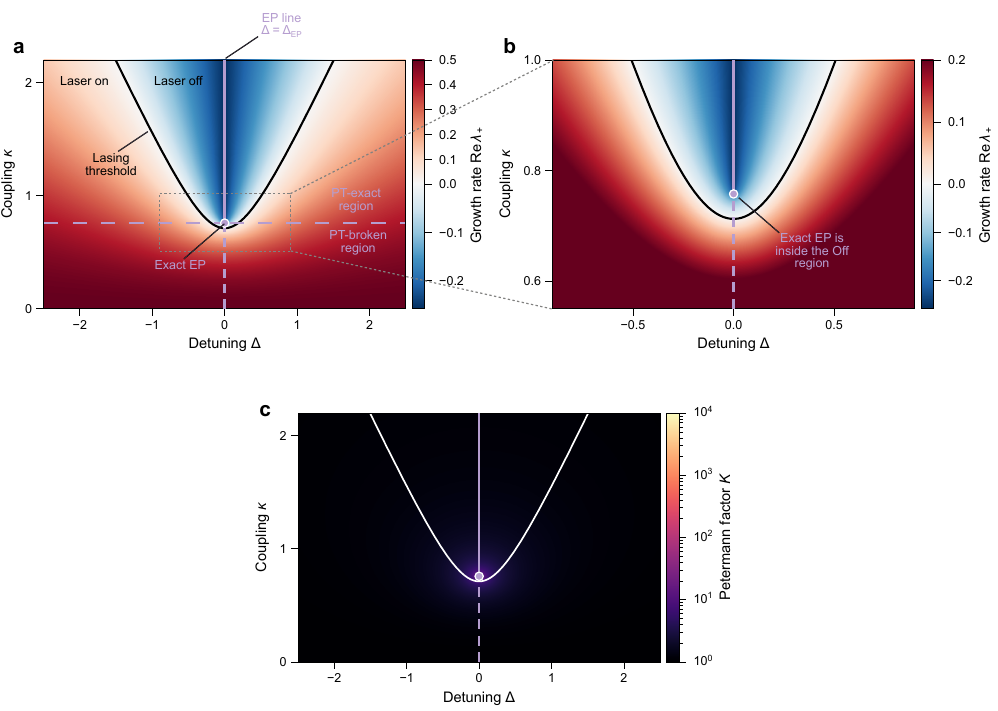}
    \caption{\textbf{Identifying the EP in the parameter space.} \textbf{a}, Maximum of the real parts of the two eigenvalues of the system as a function of $\Delta$ and $\kappa$. The region where the value is below zero (blue) indicates the near-EP Off region. \textbf{b}, Zoom-in of the near-EP region. The exact EP is always inside the Off region. \textbf{c}, Petermann factor increases when approaching the EP and diverges at the EP.}
    \label{fig:ep1}
\end{figure}

For a non-lasing region to exist, the total loss must exceed the total gain, i.e., $G_A+G_B<2\ell$. The boundary of the non-lasing region is a hyperbola in the $(\Delta,\kappa)$ space, as shown in Fig. \ref{fig:ep1}. Importantly, the vertex of this hyperbola is given by:
\begin{gather}
    \Delta_{\mathrm{vertex}} = 0 \\ 
    \kappa_{\mathrm{vertex}} = \sqrt{(G_A-\ell)(\ell-G_B)}
\end{gather}

and the distance from the EP to the vertex is:

\begin{equation}
    \kappa_{EP} - \kappa_{\mathrm{vertex}} = \frac{G_A-G_B}{2} - \sqrt{(G_A-\ell)(\ell-G_B)} = \frac{1}{2}\left( \sqrt{G_A-\ell} - \sqrt{\ell-G_B}\right)^2 > 0
\end{equation}

This distance is always greater than zero for the gain-loss configuration considered here, and thus, the EP is always inside of the Off region. This implies that the exact EP in this system cannot be observed in the lasing regime: one can observe the dynamics of cavity modes by measuring amplified spontaneous emission (ASE) spectra, but can never observe lasing exactly at the EP. An example of the location of the exact EP is shown in Fig. \ref{fig:ep1}a,b. However, based on all experimental evidence presented in the main text, the emerging physical effects (square-root L-I, single-mode lasing and spiking) are observed not exactly at the EP, but at the near-EP critical points, where the laser turns back on after turning off at the EP. We see that the EP line $(\Delta=\Delta_{EP})$ always lies exactly in the middle of the Off region (when sweeping $\Delta$). Thus, we define the operating point of the system by setting the detuning from this EP line, that is, $\Delta-\Delta_{EP}$. Tuning $\Delta$ experimentally allows us to cross the EP line and to observe the emerging effects near the critical line. Experimentally, the EP line is identified as the middle of the above-threshold Off region (cf. Fig. 2a of the main text).  

This has an important consequence for sensing: the Petermann factor only diverges at the exact EP (Fig. \ref{fig:ep1}c) , which cannot be observed in the lasing regime, as we just demonstrated. The Petermann factor will still increase when approaching the EP line at non-EP coupling, but it will always stay finite. This is what allows us to demonstrate phase sensing without the Petermann noise penalty.

\begin{figure}
    \centering
    \includegraphics[width=0.9\linewidth]{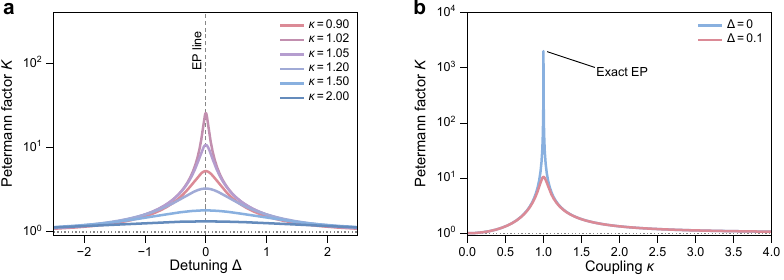}
    \caption{\textbf{Petermann factor dependence on detuning and coupling.}  \textbf{a}, Petermann factor as a function of $\Delta$ for several values of $\kappa$. It always has a maximum on the EP line $\Delta = \Delta_{EP}$. \textbf{b}, Petermann factor as a function of $\kappa$ on the EP line (blue) and slightly off the EP line (red). }
    \label{fig:ep2}
\end{figure}

\subsection{Square-root L-I curve}\label{sec:sqrt}
\begin{figure}
    \centering
    \includegraphics[width=0.9\linewidth]{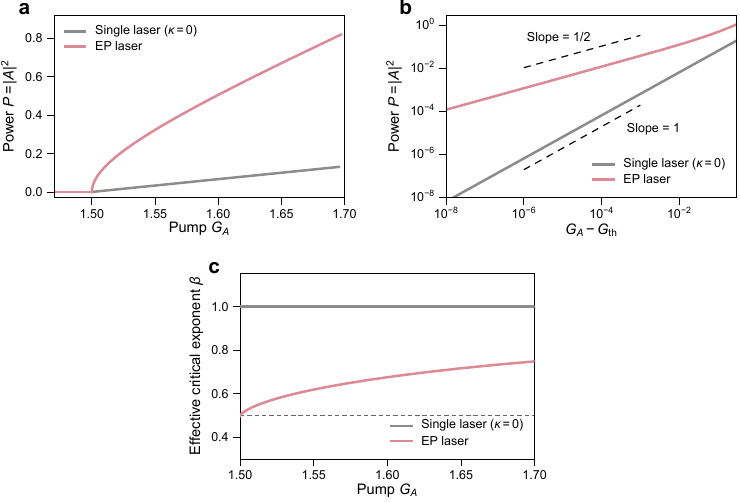}
    \caption{\textbf{Square-root scaling of the L-I curve}. \textbf{a}, Calculated L-I curves of the EP laser (red) and a single laser (gray). \textbf{b}, Same data shown in log-log scale: the EP laser L-I curve has a slope of $1/2$, while a single laser follows the standard linear dependence with slope equal to $1$. \textbf{c}, Effective critical exponent calculated from the same data as $\beta=d(\mathrm{log}P)/d(\textrm{log}(G_A-G_{th}))$. The critical exponent of the EP laser is equal to $1/2$ at the threshold and slightly increases when increasing the pumping, while the critical exponent of a single laser is equal to $1$ everywhere. }
    \label{fig:sqrt}
\end{figure}

Here we show that the single-mode model can produce the experimentally observed power-current dependence. Using the single-mode model of the previous section, we operate the laser at the near-EP critical point and increase the pumping $G_A$. As shown in Fig. \ref{fig:sqrt}, the EP laser L-I curve follows a square-root dependence, that is, $P\propto  \sqrt{G_A-G_{th}}$, while the single laser (we set $\kappa=0$ in the simulation with other parameters fixed) follows the standard linear dependence, $P\propto(G_A-G_{th})$. To demonstrate this quantitatively, we show the same data in log-log coordinates, where it can be seen the slope is close to $1/2$, and calculated the effective critical exponent $\beta$ defined as:
\begin{equation}
    \beta=\frac{d \ \mathrm{log}P}{d\ \mathrm{log}(G_A-G_{th})}
\end{equation}
The effective critical exponent describes the local power-law exponent of the L-I curve, that is, locally, $P\propto (G_A-G_{th})^\beta$ is satisfied. The critical exponent $\beta=1/2$ at the threshold and increases when tuning away from the EP, while for the single laser, $\beta=1$ everywhere.

\subsection{Controlling pumping and detuning in the experiment}

The main sweep parameter in the experiment is the injection current of cavity A, $I_A$. In terms of the simulation parameters, it modifies two parameters simultaneously, the cavity A gain $G_A$ and the cavity detuning $\Delta$. The (unsaturated) gain $G_A$ has a simple dependence on the current (we work with non-normalized variables in units of m$^{-1}$ as seen in the traveling-wave model):

\begin{equation}
    G_A'=\frac{dG'}{dI} I_A
\end{equation}

where the proportionality constant $dG'/dI$ is extracted from the experiment, for example, via the Hakki-Paoli method \cite{SI:hakki1973cw, SI:hakki1975gain}. Typical values in QD lasers are roughly $dG'/dI \approx 1$~cm$^{-1}$mA$^{-1}$ \cite{SI:shi2026exploring}. 

The change in detuning comes from two effects: thermo-optic shifts and the linewidth enhancement factor. The carrier-induced detuning change (due to the LEF) is:
\begin{equation}
    \Delta_c' = \frac{ \alpha_H }{2} \frac{dG'}{dI} I_A
\end{equation}
The thermal detuning change is:
\begin{equation}
    \Delta_T' = \frac{d\Delta'}{dI} I_A
\end{equation}
where we estimated from the experiment that $d\Delta' / dI \approx 280$~m$^{-1}$mA$^{-1}$.

Summing the contributions, we get:
\begin{equation}
    G_A' \approx 100 \ \mathrm{\frac{m^{-1}}{mA}} \ \times \ I_A
\end{equation}
and
\begin{equation}
    \Delta' \approx 290 \ \mathrm{\frac{m^{-1}}{mA}} \ \times \ I_A
\end{equation}
The detuning thus changes quicker than the gain. Moreover, in semiconductor lasers with higher values of LEF, such as QW or QCL lasers, this will be more apparent. Thus, we use the detuning $\Delta$ as the main knob in the simulations, keeping in mind that the gain $G_A$ changes slower when changing the injection current. 

\begin{figure}
    \centering
    \includegraphics[width=0.95\linewidth]{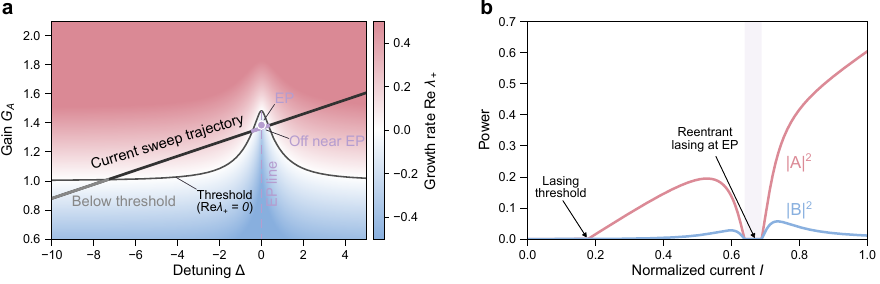}
    \caption{\textbf{Reentrant lasing in the $\Delta-G_A$ parameter space.} \textbf{a}, When sweeping the injection current to cavity A, the system follows a tilted straight line trajectory in this parameter space. The trajectory starts below threshold, goes above threshold at $G_A\approx 1$, and then goes back below the lasing threshold near the EP before going back above the threshold. This results in the reentrant lasing observed in the experiment. \textbf{b}, Simulated L-I curves showing the power in cavities A and B. }
    \label{fig:delta-g}
\end{figure}

However, in order to reproduce the results of Fig. 2a of the main text, it is possible to parametrize the parameters $G_A$ and $\Delta$ in the following way, with a single parameter $I$:
\begin{gather}
    G_A = \alpha I \\ 
    \Delta = \beta I + \Delta_0
\end{gather}
where $\alpha$ and $\beta$ are coefficients and $\Delta_0$ is an offset. Figure \ref{fig:delta-g} explores the ($\Delta$, $G_A$) parameter space of the system. The trajectory that the device follows when the injection current is swept in the experiment is a straight line in this space. A sweep along this trajectory correctly reproduces the experimental result of reentrant lasing, as shown in Fig. \ref{fig:delta-g}b (cf. Fig. 2a of main text). 

\begin{figure}
    \centering
    \includegraphics[width=0.8\linewidth]{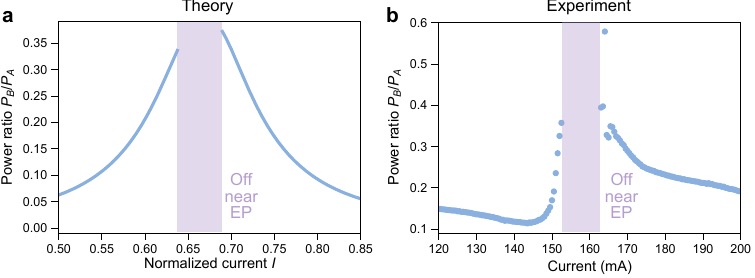}
    \caption{\textbf{Power ratio of cavities $A$ and $B$ near the EP.} \textbf{a}, Calculated ratio $|B|^2/|A|^2$ from the sweep in Fig. \ref{fig:delta-g}. \textbf{b}, Experimentally measured ratio.}
    \label{fig:power_ratio}
\end{figure}

The theoretical model also correctly reproduces the behavior of the power ratio in the two cavities near the EP. Fig. \ref{fig:power_ratio} shows the calculated and measured ratio $|B|^2/|A|^2$: it rises when approaching the near-EP turn-off region and falls off when tuning away from the EP.

\subsection{Spiking due to inter-cavity hole burning}

\begin{figure}
    \centering
    \includegraphics[width=0.9\linewidth]{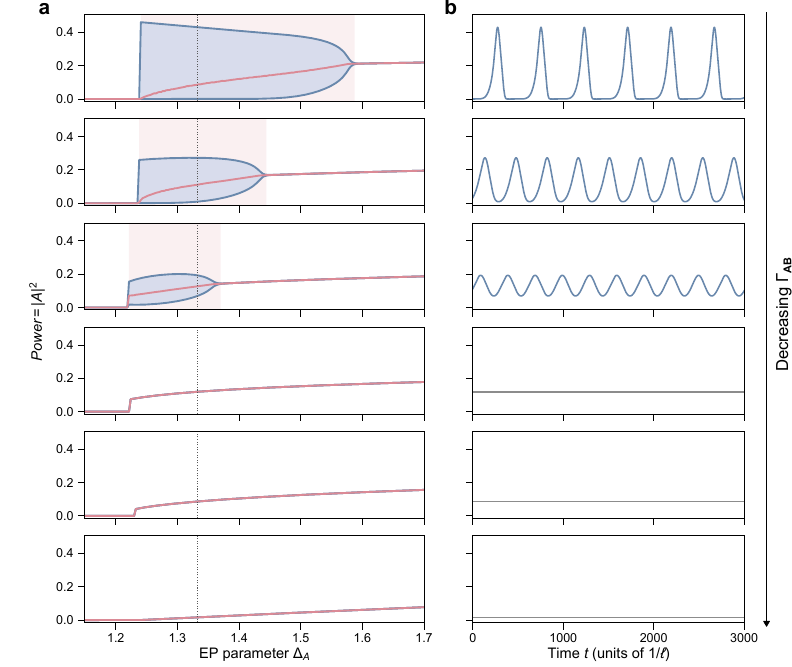}
    \caption{\textbf{Spiking dynamics depending on inter-cavity hole burning strength.} \textbf{a}, Spiking bifurcation diagrams with decreasing inter-cavity hole burning strength $\Gamma_{AB}$. The spiking region disappears when the overlap integral is decreased below a certain threshold value. \textbf{b}, Corresponding spiking time-traces taken at $\Delta$ values indicated by the vertical dotted lines in \textbf{a}.}
    \label{fig:spikes}
\end{figure}

Here we show that inter-cavity hole burning is necessary to observe neuron-like spiking dynamics. Fig. \ref{fig:spikes} shows several bifurcation diagrams similar to Fig. 3 of the main text with decreasing values of $\Gamma_{AB}$. The spiking region becomes narrower and eventually disappears at small values of $\Gamma_{AB}$. This effect is related to the instability observed in ref. \cite{SI:erzgraber2008dynamics}, to the effect known as coherence resonance in excitable systems \cite{SI:pikovsky1997coherence, SI:dubbeldam1999excitability, SI:giacomelli2000experimental}, and possibly to the phenomenon of dynamic gain observed at a lasing EP in ref. \cite{SI:gao2024dynamic}.

The repetition rate of the spikes is fitted with the following Kramers-type dependence:
\begin{equation}
    \nu_s = \nu_0 e^{-b(I_0-I)^p}
\end{equation}
where $\nu_0$, $b$, $I_0$ and $p$ are fitting parameters. This indicates that the spiking mechanism is noise-induced escape from an effective potential well. From fitting the experimental data, we obtained $p=2.13$, which is consistent with the following form of the potential:
\begin{equation}
    V(E) \propto -(I_0-I)E^2 + c_4 E^4
\end{equation}
whose barrier height is proportional to:
\begin{equation}
    \Delta V \propto (I_0-I)^2
\end{equation}
Thus, a Kramers escape law from this potential would have the form $\nu_s \propto e^{-\Delta V} \propto e^{-(I_0-I)^2}$, consistent with the fit.

\clearpage

\section{Sensing at the critical point}\label{sec:sensing}

\subsection{Accessing the critical point by optical feedback}

We start by showing that we can tune the system through the critical point by keeping the pumping strength and detuning constant and adjusting the feedback phase in the experiment shown in Fig. 4 of the main text. This allows us to measure small changes of the feedback phase. We use the single-mode model, and for simplicity, reduce it to a Class-A model by eliminating the carrier dynamics. We also add optical feedback with feedback strength $\eta$, phase $\varphi$ and time-delay $\tau$:

\begin{gather}
    \frac{dA}{dt} = \left( g_0(1+i\alpha_H)n_0^A-\ell+i\Delta \right)A + \left[ i\kappa + g_0(1+i\alpha_H)\Gamma_{AB}n_{AB}\right]B + i\eta e^{i\varphi} A(t-\tau) \\ 
    \frac{dB}{dt} = \left( g_0(1+i\alpha_H)n_0^B-\ell \right)B + \left[ i\kappa + g_0(1+i\alpha_H)\Gamma_{AB}n_{AB}^* \right]A + i\eta e^{i\varphi} B(t-\tau) \\ 
    n_0^A \to \frac{J_A T_1}{1+|A|^2} \\ 
    n_0^B \to \frac{J_B T_1}{1+|B|^2} \\ 
    n_{AB} \to - \frac{T_{AB}}{T_1} (n_0^A+n_0^B) AB^*
\end{gather}

\begin{figure}[b]
    \centering
    \includegraphics[width=0.6\linewidth]{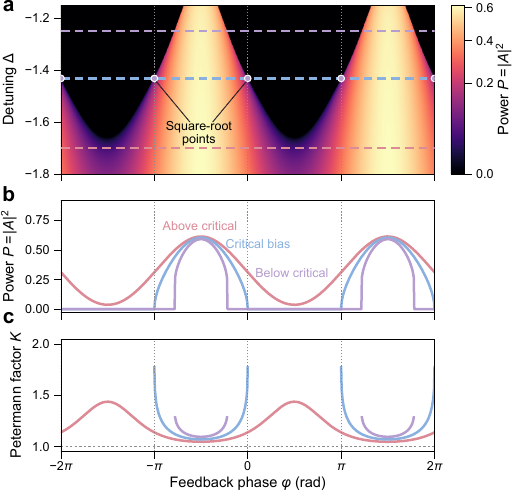}
    \caption{\textbf{Sensing response to change in feedback phase.} \textbf{a}, Output power map in $\Delta-\varphi$ coordinates. Dashed lines correspond to power slices shown in \textbf{b} and \textbf{c}. \textbf{b}, Output power curves at three different values of detuning. \textbf{c}, Petermann factor curves at the same values of detuning. Importantly, the Petermann factor stays finite at the square-root point.}
    \label{fig:sens1}
\end{figure}

The dependence of optical power on the detuning $\Delta$ and feedback phase $\varphi$ is shown in Fig. \ref{fig:sens1}. At higher detuning, the device is above the lasing threshold for all $\varphi$, and the output power dependence on $\varphi$ is nearly sinusoidal. Reducing the detuning, regions of zero power appear and at a critical value of the detuning, the square-root sensitivity points appear (Fig. \ref{fig:sens1}b). Below the critical bias the zero-power regions become broader. As shown in Fig. \ref{fig:sens1}, the Petermann factor remains finite everywhere where power is non-zero including the critical points.

\begin{figure}
    \centering
    \includegraphics[width=0.8\linewidth]{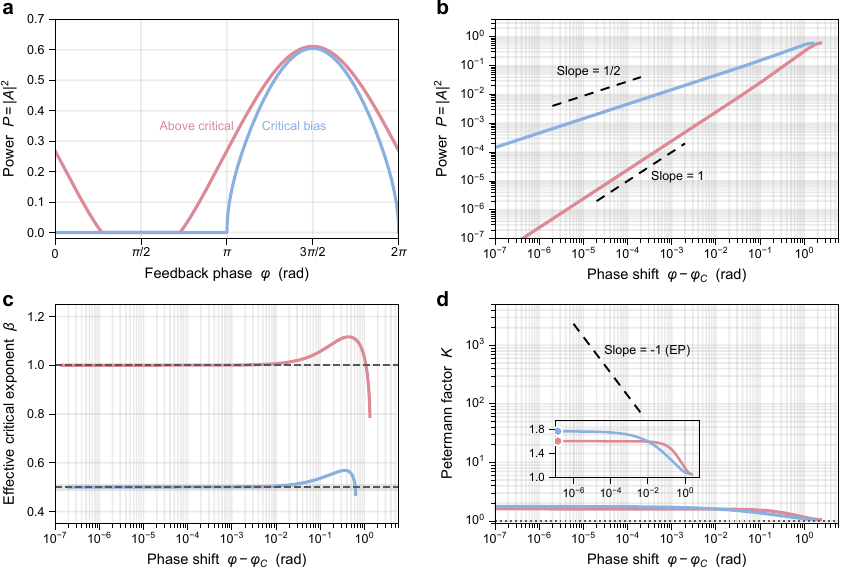}
    \caption{\textbf{Square-root sensing response}. \textbf{a}, Output power as a function of feedback phase in linear scale. \textbf{b}, Same in log-log scale, showing the $1/2$ slope for the critical case, corresponding to a square-root dependence. \textbf{c}, Calculated effective critical exponent. \textbf{d}, Petermann factor saturates at a constant value when approaching the critical point, instead of diverging like in the EP case.}
    \label{fig:sens2}
\end{figure}

\subsection{Noise at a non-EP critical point}
Consider a simplified model for sensing at a critical point that is not affected by mode non-orthogonality. We write down a phenomenological model for a field $E$, which reproduces the square-root dependencies observed in the experiment:

\begin{equation}
    \frac{dE}{dt}=\left( \mu - |E|^4 \right)E + \eta_E
\end{equation}

with

\begin{gather}
    \mu \equiv 1 + C \mathrm{cos}\varphi \\ 
    \langle\eta_E(t)\eta_E(t')\rangle = 2D \delta(t-t')
\end{gather}

where $E$ is an electric field amplitude (that is, the experimental observable is $P=|E|^2$), $C$ is a feedback strength parameter, $\eta_E$ is a Langevin noise term with noise strength $D$, and $\varphi$ is the feedback phase. 

The steady-state solution is $E_0=\mu^{1/4}$ and therefore $P_0=\mu^{1/2}$. The critical point $\varphi_C$ is given by $\mu=0 \leftrightarrow 1+C \mathrm{cos}\varphi_C=0$. For $C>1$, near the critical point we can Taylor-expand $\mu \approx - C \mathrm{sin}\varphi_C \times (\varphi-\varphi_C)$. Therefore, $P\propto \sqrt{\varphi-\varphi_C}$ and the responsivity scales as:
\begin{equation}
    \frac{dP}{d\varphi} \propto |\varphi-\varphi_C|^{-1/2}
\end{equation}

To find the noise scaling law, add a small perturbation: $E\to E_0 + \delta E$. Linearizing, we get the equation for $\delta E$:

\begin{equation}
    \frac{d \delta E}{dt} = \left( \mu - 5E_0^4 \right) \delta E + \eta_E = -4\mu \delta E + \eta_E
\end{equation}

where we used $E_0=\mu^{1/4}$. This is an Ornstein-Uhlenbeck process whose variance is known:

\begin{equation}
    \langle \delta E^2\rangle = \frac{D}{4\mu}
\end{equation}

The power fluctuation is connected to the field fluctuation as:
\begin{equation}
    \delta P = 2E_0 \delta E
\end{equation}

and therefore the power variance:

\begin{equation}
    \langle \delta P^2\rangle = 4 E_0^2  \langle \delta E^2\rangle  = \frac{D}{\sqrt{\mu}} \propto D (\varphi-\varphi_C)^{-1/2}
\end{equation}

And therefore the output-power noise strength $\sigma_P=\sqrt{\langle \delta P^2\rangle}$ is equal to:

\begin{equation}
    \sigma_P \propto |\varphi-\varphi_C|^{-1/4}    
\end{equation}

which shows that without the Petermann-factor-induced noise, the responsivity diverges faster than the corresponding noise. 

It is important to note critical slowing down, which ultimately limits the advantage of this sensing setup to single-shot measurements. Going back to the perturbation equation, and noting that it is similar to a simple equation with a relaxation time constant $\tau_{rel}$:

\begin{equation}
    \frac{d \delta E}{dt} = -4\mu \delta E + \eta_E = -\frac{\delta E}{\tau_{rel}} + \eta_E
\end{equation}

Therefore the relaxation time is $\tau_{rel}=1/(4\mu) \propto |\varphi-\varphi_C|^{-1}$. This means that the noise correlation time also diverges, thus limiting the amount of independent measurements that can be performed per unit time. Thus, in experiments where averaging over many samples is performed, the sensing advantage disappears because of the critical slowing down.

\begingroup
\renewcommand{\refname}{Supplementary References}

\endgroup

\typeout{get arXiv to do 4 passes: Label(s) may have changed. Rerun}

\end{document}